\documentclass[%
 reprint,
superscriptaddress,
nofootinbib,
 amsmath,amssymb,
 aps,
 prfluids,
  onecolumn,
]{revtex4-2}

\usepackage{graphicx}
\usepackage{dcolumn}
\usepackage{bm}
\usepackage{amsmath, amsfonts, amssymb}
\usepackage{mathtools,color}
\usepackage{duckuments} %

\def\n{\bm{n}}

\def\nuHat{\bm{\hat{\nu}}}
\def\sHat{\bm{\hat{s}}}
\def\zHat{{\bm{\hat{z}}}}

\def\u{\bm{u}}

\def\s{\mathbf{s}}
\def\x{\bm{x}}
\def\y{\bm{y}}
\def\r{\bm{r}}
\def\a{\bm{a}}
\def\f{\bm{f}}
\def\F{\bm{F}}
\def\L{\bm{L}}
\def\d{\partial}

\def\q{\bm{q}}
\def\U{\bm{U}}
\def\V{\bm{V}}
\def\c{\bm{c}}
\def\BTheta{\boldsymbol{\Theta}}

\def\sig{\bm{\sigma}}

\def\T{\bm{T}}
\def\I{\mathbf{I}}

\def\Stokeslet{\mathcal{G}}

\def\A{\mathrm{A}}

\newcommand{\SL}{\mathcal{S}}
\newcommand{\DL}{\mathcal{D}}

\graphicspath{{figures/}}
 
\begin{document}
 
\let\WriteBookmarks\relax
\def\floatpagepagefraction{1}
\def\textpagefraction{.001}

\title{Boundary integral equations for multivalued director fields:\\ Immersed bodies in 2D liquid crystals and active nematics}
 
\author{Carsen Grote}
\email{carsen.grote@wisc.edu}
\affiliation{Department of Mathematics, University of Wisconsin--Madison, 480 Lincoln Dr., Madison, WI 53706}
\author{Thomas G.~J.~Chandler}
\email{tgjchandler@unc.edu}
\affiliation{Department of Mathematics, University of North Carolina at Chapel Hill, 120 E. Cameron Avenue, Chapel Hill, NC 27599}
\author{Saverio E.~Spagnolie}
\email{spagnolie@math.wisc.edu}
\affiliation{Department of Mathematics, University of Wisconsin--Madison, 480 Lincoln Dr., Madison, WI 53706}
\affiliation{Department of Chemical and Biological Engineering, University of Wisconsin--Madison, 1415 Engineering Dr, Madison, WI 53706}

\begin{abstract}
Bodies in a nematic liquid crystal (LC) interact through the elasticity of the fluid medium. In an active nematic, bodies also interact through the fluid flow generated by active stresses. To rapidly and accurately compute these interactions, we develop a boundary integral formulation in the one-constant approximation of LC elasticity in the limit of small rotational viscosity (an elastostatic limit) in two dimensions. Since a director field can generically wind around an immersed boundary by a half-integer turn, the standard Green's representation of the director angle is shown to be incomplete. We complete the formulation by decomposing the director angle into a single-valued part, and a collection of multivalued harmonic functions placed in a virtual domain, which carry the topological charges of each immersed body. Discretization and quadrature choices are motivated by the need to resolve topological pseudodefects, where the director angle undergoes a smooth but rapid variation near a surface, particularly at large surface anchoring strength. Numerous examples are provided, from activity-influenced elastic interactions between confined bodies, to the tuning of rotation direction of a gear-like body by the LC anchoring strength. We show that an extensile bend-driven active flow can stabilize fluid-body interactions, and that the instant a generic body is introduced into an elastostatic active nematic, the fluid velocity becomes logarithmically unbounded. 
\end{abstract}

\maketitle

\section{Introduction}
\label{sec: Introduction}
Anisotropic fluids, consisting of elongated molecules or composites with orientational order, are prevalent in both natural and synthetic settings.  Examples in biology include mucus \cite{tg62, vhv93, fdoa19}, biofilms \cite{sbspw08, fw10,HRS2019, NJL2023, yan2016vibrio, li2024agent, nam2025morphogenesis} and cytoplasm \cite{Shelley16, nd17,mgslvbk21,mdpvta24}; a ubiquitous engineering example is a liquid--crystal display (LCD) \cite{Kawamoto02}. In a nematic liquid crystal (LC), the components possess fore-aft symmetry, and below a critical temperature or above a critical concentration, tend towards alignment \cite{Onsager49,degennes1993}. In an `active nematic', the elongated components expend energy to exert stress on the surrounding fluid, which drives a flow \cite{diys18}. The cytoplasmic systems above are of this type, as are colonies of motile \textit{E.~coli} \cite{vcht08,dbbflmmp18}, \textit{B.\ subtilis} \cite{ydvk19}, cyanobacteria \cite{rgcs24} and \textit{Myxococcus} cells \cite{caws21}. At low particle concentration such systems are often termed active suspensions \cite{ss15}, and the anchoring between active and passive components serves as a bridge between the low and high concentration limits \cite{los25}. 

Emergent order in both passive and active nematics is upended upon the insertion of bodies, or inclusions, owing to surface anchoring conditions. LC configurations around rigid particles have been explored extensively \cite{Stark01,Musevic17,Musevic17b,Smalyukh18}. If the body is soft, a competition of deformations ensues \cite{cs24a}. In an active nematic, in response to both elastic and active fluid stresses, immersed bodies can exhibit complex dynamics, investigated with spherical particles \cite{scdhd12,flscm12,ls22}, rods \cite{rhbsrr26}, deformable droplets \cite{sc24, nhcsmgt25, Sariyar2026, m5ck-v2q3}, and gear-like bodies \cite{rzd23, ha23}. The microtubule network of human mitotic spindles behaves as an active nematic \cite{mkbmsn26}, and chromosomes embedded in oocyte spindles interact through its elasticity \cite{krn24}. As will be shown, confinement can have an outsized effect on particle transport and deformation in an active fluid, which has been investigated experimentally \cite{wwdkg13,cvabdd20,scppd26}, numerically \cite{wg12,ry13,tas17,sdty17,vbhb20,yol24,m5ck-v2q3}, and analytically \cite{Freund23,Freund24,cs25,m5ck-v2q3}.

Computing the director field and elastic forces on one or more immersed bodies in a passive nematic is already non-trivial, due to long-range interactions, nonlinearity, and topological constraints. Surface anchoring (the orientation and degree to which the LC is ordered along any immersed or confining surfaces) plays a critical role in LC systems. Strong tangential surface anchoring introduces topological defects along boundaries \cite{vl83}. At finite anchoring strength, these `boojum' defects vanish into a virtual domain inside of the body, and the director field instead smoothly but rapidly rotates along the surface. The LC director field near these points of smooth, rapid variation, called pseudodefects, produces large elastic stresses, driving elastic interactions between confined bodies in both active and passive nematics 
\cite{pslw97,lpcs98,tspt02,slkkp05,mstrz06,srztpbom07,lms09,tst12,cs24}. In active nematics, large gradients in the director field also strongly affect the local flow \cite{scdhd12,Thampi2013,tgy14,gbmm13,Giomi2014,drbhd15,srmb18}, and introduce new computational challenges. Approaches vary in how boundaries are represented, and how stresses are communicated between fluid and solid elements. Such coupling has been addressed using phase-field \cite{PhysRevLett.119.108002, Singh2020}, immersed boundary \cite{whitfield2016, ksp19, nesa20, lcg21}, and finite element \cite{ Mirza2025, Nestler_2022, yang2025} methods. Agent-based approaches, which track each component independently, are also becoming viable for increasingly large system sizes \cite{Yan2022, agg20}. 

In this paper we develop and implement a boundary integral method for either passive liquid crystals or active nematics in two dimensions. Boundary integral methods have been used to efficiently solve a range of problems across engineering and physics \cite{Kress, HsiaoBIEs}. These methods offer dimensionality reduction by reformulating the solution in the bulk in terms of an integral over the immersed and/or confining boundaries. In addition, the resulting equations can be solved with controllably accurate quadrature schemes, and are amenable to fast algorithms such as the Fast Multipole Method (FMM) \cite{Greengard1987, Malhotra2018}, further expanding the domain of problems that can be feasibly solved \cite{nazockdast2017fast, wang2007parallel}.

The method to be described is applicable to two-dimensional systems with a single Frank elastic constant, equally penalizing bend and splay, and vanishing rotational viscosity. Such fluids are elastostatic: the nematic director field is quasi-static and is characterized by a harmonic director angle, which is unaffected at leading order by the fluid flow. This in turn allows for the solution of the fluid flow using a boundary integral method, which in the case of the active nematic includes a bulk active forcing \cite{pm87, 
Pozrikidis_1992}. 

Topological charges and defects require care to incorporate accurately. The most straightforward boundary integral representation, as we will show, introduces a linear operator with an incomplete range: it cannot be used to represent solutions near a body with a non-trivial topological charge. We present a method of completing the range of this operator by placing singularities inside the virtual domain. The approach is similar to that described by Mikhlin for Laplace's equation \cite{Mikhlin57} (see also \cite{ggm93,hw05}), but using a harmonic conjugate to the logarithmic virtual singularities used in that setting, and to that described by Power and Miranda for the Stokes equations \cite{pm87}. The completed representation can be used for immersed bodies or bulk defects of any topological charge. In addition, the $\pi$-rotational symmetry of the director field results in a nonlinear Robin-like boundary condition for the director angle on surfaces; this boundary condition is inserted directly into the integral operator, and we present a means of rapid relaxation to the solution. 

The method is implemented and used to solve a number of problems in the fluid-mediated interactions between bodies in elastostatic nematic LCs and active nematics. These examples reveal a complex interplay between active and elastic forces, which depend on the boundary geometry. In the passive setting, defect positioning largely determines the resulting elastic forces and dynamics. Introducing activity quickly dominates the dynamics and bulk flows. The results include the identification of a bifurcation for a circular body in a confined elastostatic active nematic: the centered position, which is unstable in the passive nematic, is stabilized beyond a critical extensile activity strength, reminiscent of the centering and decentering of nuclei in biological cell division \cite{gw13,gfh16,nrns17}. Then, two confined triangles are shown to relax to a symmetric equilibrium for either zero or extensile active stress, due in part to an unexpected stabilizing contribution of the bend-driven active flow. Contractile activity, on the other hand, results in a symmetry-breaking instability and more complex dynamics. The method is finally applied to the activity-induced rotation of a gear, as explored experimentally in \cite{rzd23} and analytically in \cite{ha23}.

The paper is organized as follows. In \S\ref{sec: Equations of motion}, we derive the governing equations for elastostatic nematic LCs and active nematics, along with the elastic, viscous, and active contributions to the traction along each surface. The boundary integral equations for the director field and flow fields, along with the method of completion, are presented in \S\ref{sec: Boundary integral equations}.
In \S\ref{ref:Numerical solution} the discretization and quadrature schemes and numerical treatment of pseudodefects are discussed. A sequence of sample problems is explored in detail in \S\ref{sec: Examples}, revealing new physical phenomena. We conclude with a summary and discussion in \S\ref{sec: Conclusion}. 

\section{Governing equations}
\label{sec: Equations of motion}

\subsection{Equilibrium configuration of a nematic LC with multiple inclusions}
\label{subsec: Nematic order}

\begin{figure}
    \centering
    \includegraphics[width=.6\linewidth]{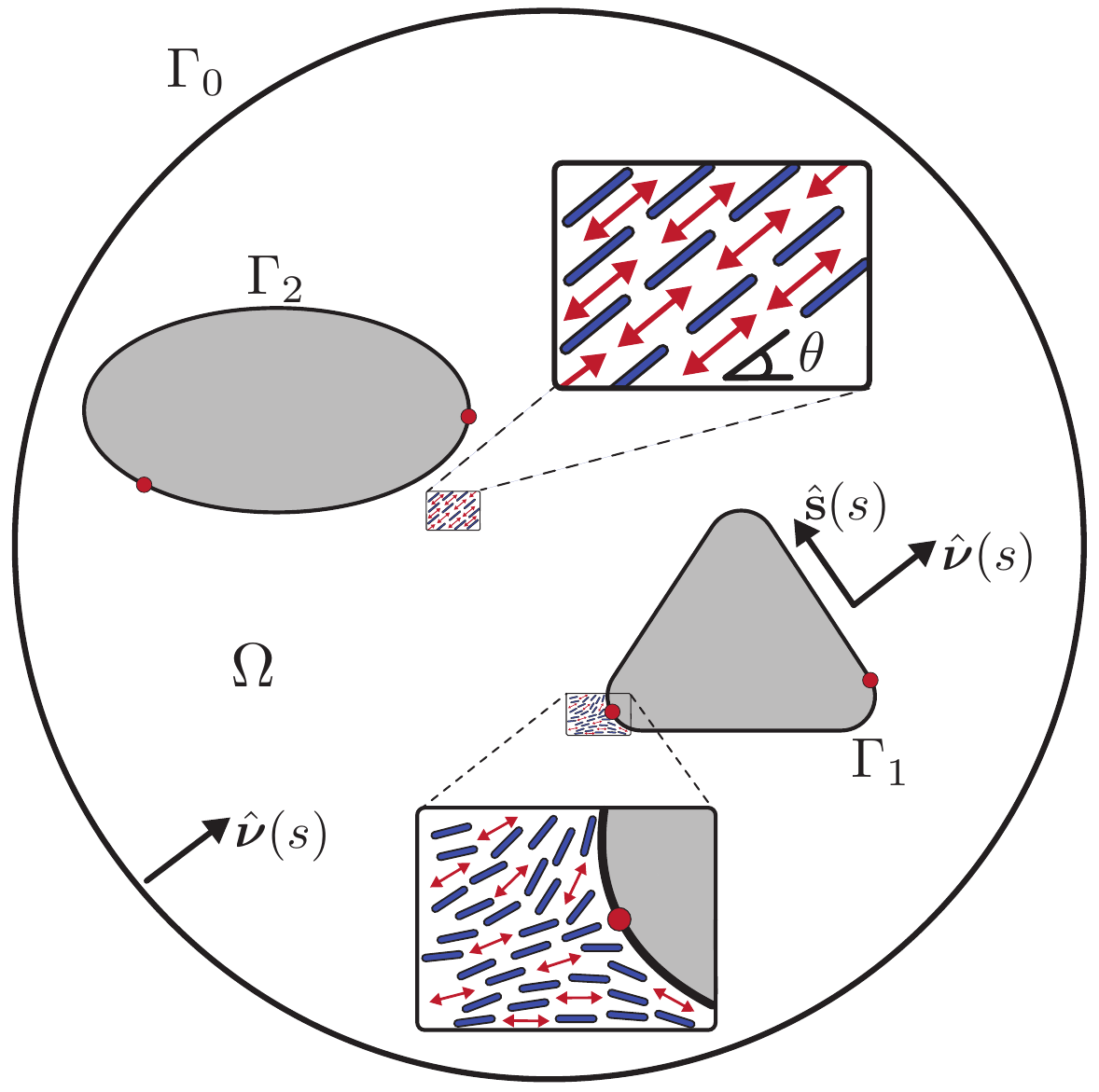}
    \caption{Problem setup. Rigid bodies immersed in a bounded, two-dimensional active nematic. The liquid crystal is described by a director field $\n = (\cos\theta, \sin\theta)$ with director angle $\theta(\x)$. The fluid domain is denoted by $\Omega$, and the boundary of the $i^{th}$ immersed body is denoted by $\Gamma_i$. The multiply-connected boundary, $\Gamma$, is the union of the $N$ internal boundaries, $\Gamma_1,\dots,\Gamma_N$, and (if present) an enclosing boundary, $\Gamma_0$. Unit normal and tangent vectors to $\Gamma$ are written as $\nuHat(s)$ and $\sHat(s)$, where $\nuHat(s)$ points into the fluid.}
    \label{fig: problem_description}
\end{figure}

Figure~\ref{fig: problem_description} illustrates the problem setup. A two-dimensional LC, which resides in a spatial domain $\Omega$, is host to $N$ bodies or inclusions. The bodies are identified by their boundaries $\Gamma_i$, for $i\in\{1,2,..., N\}$. The problem may also include an exterior boundary, denoted by $\Gamma_0$; the complete, multiply-connected boundary of $\Omega$ is denoted by $\Gamma = \Gamma_0 \cup \Gamma_1 \cup \dots \cup \Gamma_N$ (with $\Gamma_0$ omitted when the domain is unbounded). The nematic order of the LC in $\Omega$ is described by a director field, $\n$, where $|\n|=1$ and $\n \equiv -\n$, shown as blue lines in Figure \ref{fig: problem_description}. In two dimensions, we write $\n = (\cos\theta, \sin\theta)$, where $\theta$ is the director orientation angle.

Deviations of the director field away from uniformity result in elastic stresses, represented by the Frank elastic energy \cite{degennes1993}. In the one-constant approximation, this energy is given by a Dirichlet energy,
\begin{gather}\label{eq: Dirichlet energy}
\mathcal{E} = \int_{\Omega} \frac{K}{2}|\nabla \theta|^2\,\mathrm{dA},    
\end{gather}
where $K$ is the single Frank elastic constant, which penalizes bending and splaying equally, and $\mathrm{dA}$ is an infinitesimal area element. The orientation field stemming from the Euler--Lagrange variation of $\mathcal{E}$, assuming there are no topological defects in the fluid\footnote{We assume in this paper that there are no bulk defects, but their inclusion is a straightforward extension of the representation to be derived.}, is thus harmonic,
\begin{equation}\label{eq:harmonic}
    \nabla^2 \theta = 0 \quad \text{in } \;\; \Omega.
\end{equation}
 Boundary conditions for the orientation angle arise due to surface anchoring. In this paper, we assume the Rapini-Papoular form of a weak\footnote{Weak anchoring is defined as a coupling with a finite (and not necessarily small) anchoring strength.} tangential surface anchoring energy \cite{rp69}, though the methodology may be adjusted without difficulty to handle other types of boundary conditions (e.g.~homeotropic anchoring). Namely, the system carries additional energy along the bounding surface(s), given by 
\begin{gather}\label{eq: E_W}
\mathcal{E}_W = \int_{\Gamma}\frac{W}{2}\sin^2(\theta-\phi)\,\mathrm{ds}, 
\end{gather}
where $\phi$ is the surface tangent angle, $W$ is the anchoring strength (which may vary by body and/or position), and $\mathrm{ds}$ is an infinitesimal arclength element. The natural boundary condition associated with this surface energy is a nonlinear Robin-type boundary condition, 
\begin{equation} \label{eqn: Theta BC}
    K\nuHat\cdot \nabla \theta = \frac{W}{2}\sin\left[2(\theta - \phi)\right] \quad \text{on} \quad \Gamma,
\end{equation}
where $\nuHat$ is the unit surface normal pointing into the liquid crystal.

\subsection{Topological charges and surface pseudodefects}
\label{subsubsec: Arbitrary Number of Defects}
The director field of a nematic LC may contain topological defects, points where the director field is undefined, and about which it rotates a half-integer or integer number of times on any small circuit enclosing the point \cite{vl83}. Surfaces with strong anchoring also tend to produce such defects. Tangential (homogeneous) surface anchoring commonly results in the appearance of `boojum' $-1$ defects at confined boundaries \cite{vl83}. The director angle due to a cylindrical boundary has a simple representation, appearing as two $-1$ defects placed opposite each other along the boundary and one $+2$ defect at the cylinder center \cite{cs23}. At finite anchoring strengths, the director angle instead varies rapidly but smoothly around critical points, called pseudodefects, which can often be represented as defects placed inside of virtual domains, e.g. inside the particle body, but close to the surface. At large but finite anchoring strengths, this rapid variation occurs over a boundary layer whose thickness is inversely proportional to the anchoring strength \cite{cs23}. In this paper, at finite anchoring strength there are only such smooth pseudodefects at boundaries, even if we refer to them simply as surface defects.

\begin{figure}
    \centering
    \includegraphics[width=0.8\linewidth]{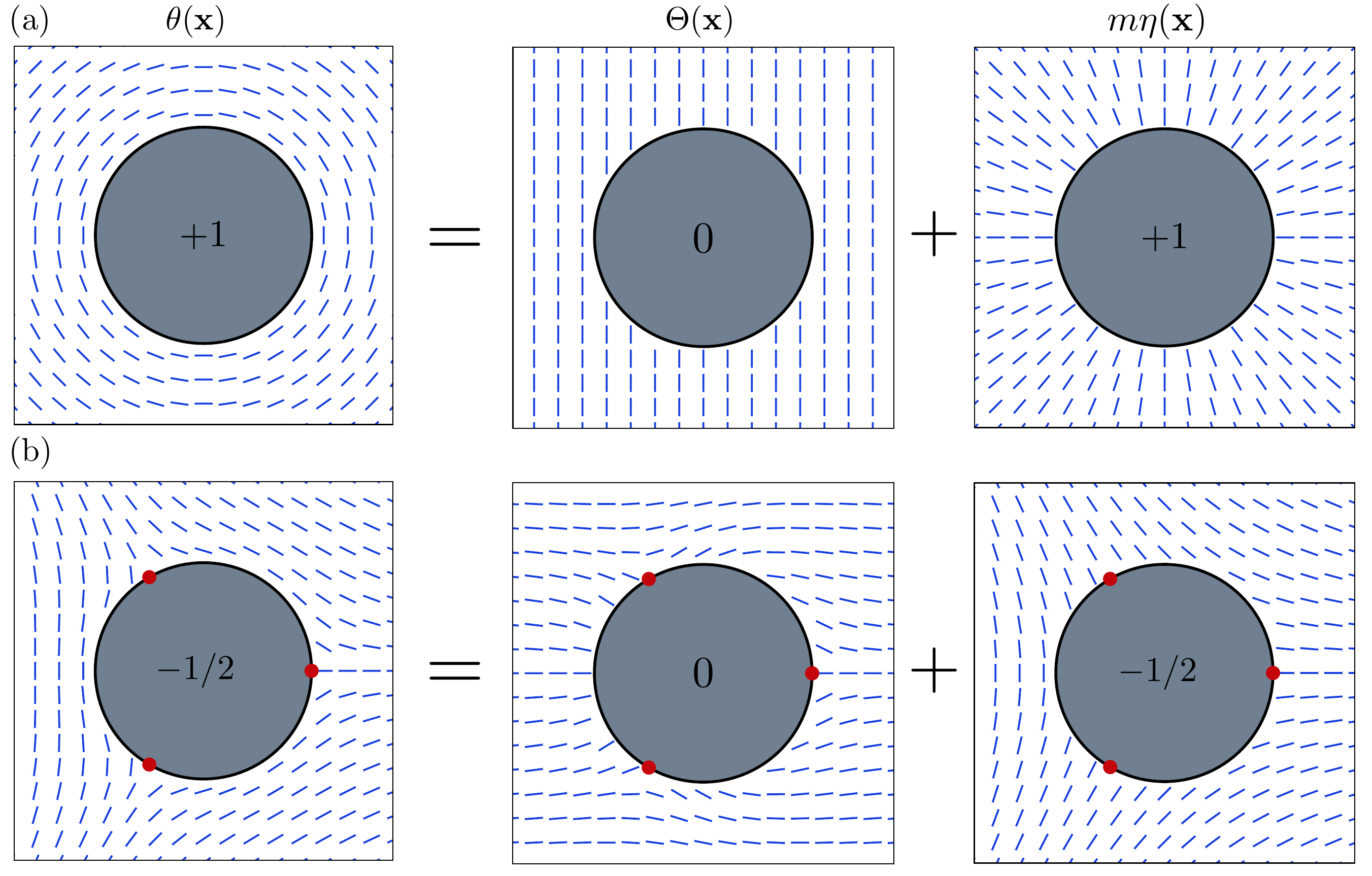}
    \caption{The director angle, $\theta(\x)$, is decomposed into a single-valued harmonic function $\Theta(\x)$, and a multivalued harmonic function which carries each body's topological charge. (a) A cylinder with a charge of $m=1$ and strong tangential anchoring. The director angle is decomposed into a uniform field, $\Theta=\pi/2$, and a radial field with unit charge, $\eta(\x)$, the argument function in \eqref{eq:eta}. (b) A cylinder with a charge of $m=-1/2$ and strong tangential anchoring, corresponding to three $-1$ surface defects. The director angle is decomposed as a multivalued harmonic function, $(-1/2)\eta(\x)$, and a single-valued field $\Theta$ which enforces the anchoring boundary conditions.}
    \label{fig: decomposition}
\end{figure}

In the example above, the total topological charge of the cylinder is zero; the two $-1$ defects in the virtual domain (appearing as two surface pseudodefects) cancel the $+2$ at the cylinder centroid. The resulting director angle, $\theta$, is thus periodic (single-valued) on any closed curve which encloses the cylinder. But this is not general: it is common for bodies to have non-zero topological charges, and $\theta$ is generally multivalued. This will present a hurdle in the Green's representation of the director angle to come. Looking forward, then, we first propose a decomposition of the director angle into single-valued and multivalued portions, meant to directly accommodate bodies of arbitrary topological charge. The decomposition is given by
\begin{gather}\label{eq: theta decomposition}
    \theta(\x) = \Theta(\x) + \sum_{k=1}^N m_k \eta_k(\x),
\end{gather}
where $\x$ denotes a point in $\Omega$, the fluid domain; $\Theta$ is single-valued on any closed curve which encloses any immersed body, and $\eta_k(\x)$ is any multivalued harmonic function which carries the body's topological charge. In this work, we choose 
\begin{equation}\label{eq:eta}
    \eta_k(\x) \coloneqq  \arg(\x - \x_0^k),
\end{equation}
which is a multivalued harmonic function outside the body centroid, $\x_0^k$. The coefficient $m_k$ is the total topological charge on the $k^{\rm{th}}$ body. 

Figure~\ref{fig: decomposition}(a) shows an example of the decomposition of $\theta$ for the case of a single cylinder with strong tangential anchoring and a topological charge of $+1$. The director lines (integral curves of the director angle field) are circles, but $\theta$ jumps by $2\pi$ upon fully traversing any such path. The decomposition above instead writes this field as a sum of a uniform vertical field, $\Theta(\x) = \pi/2$, and the argument function, which carries the needed $+1$ topological charge. Figure~\ref{fig: decomposition}(b) shows a different example, a cylinder with three surface defects (each associated with a rotation of $\theta$ along the surface by $\pi$), resulting in a $-1/2$ topological charge (the solution is computed using the method to be described). The cylinder again has strong tangential anchoring conditions. This field can be written as a single-valued harmonic function, $\Theta(\x)$, and the multivalued harmonic function $-(1/2) \eta_k(\x)$, which decreases by $\pi$ along any closed path which contains the cylinder.

Denoting by $D_k$ the number of $-1$ defects or pseudodefects on the $k^{\rm{th}}$ body, since the director angle only rotates by $\pi$ around such a defect in the fluid (since only half of the defect is visible to the LC), we have
\begin{equation}\label{eqn: Topological Charge}
    m_k= 1 - \frac{D_k}{2}.
\end{equation}
In bounded domains, the assumption of zero bulk defects restricts the number of pseudodefects along the confining boundary to $D_0 = 2(1 - \sum_{k} m_k)$ (see Appendix \ref{sec: Appendix Confining boundary}). 

For large anchoring strengths, \eqref{eqn: Theta BC} suggests a boundary layer of size $O(K/W)$ as $W/K \to \infty$, in which the director angle rotates from one bulk orientation to another. This scaling will inform various numerical decisions in \S\ref{ref:Numerical solution}.

\subsection{Fluid flows for elastostatic nematic LCs and active nematics}
\label{subsec: Fluid flow}
Flows are generic in both nematic LCs and in active nematics. A nematic LC flows as the director field relaxes towards equilibrium. Bodies immersed in a nematic LC that experience a net force or torque, either through external forcing or by elastic surface stresses, also drive a flow as they move in response. Active nematics, in addition to the elasticity-guided relaxation above, flow due to internal active stresses. We denote the fluid velocity at position $\x$ by $\u(\x)$. In the limit of large viscous damping relative to inertial effects (the zero Reynolds number limit), momentum balance is written as
\begin{align}\label{eq: Cauchy}
    -\nabla p + \nabla \cdot \bm{\tau} &= \bm{0},
\end{align}
where $\bm\tau$ is the deviatoric (trace-free) stress tensor and $p$, the pressure, is a Lagrange multiplier which enforces fluid incompressibility, $\nabla \cdot \u= 0$. The deviatoric stress is decomposed as $\bm\tau = \sig_e+\sig_v+\sig_a$, where $\sig_e$ is an elastic stress, $\sig_v$ is a viscous stress, and $\sig_a$ is an active stress (which is zero in the case of a passive nematic LC).

The elastic (Ericksen) stress arises by variation of the Dirichlet energy $\mathcal{E}$ in \S\ref{subsec: Nematic order} \cite{degennes1993}, resulting in
\begin{gather}
    \sig_e \coloneqq \frac{K}{2}|\nabla\theta|^2 \I - K\nabla\theta\nabla\theta,
\end{gather}
using dyadic notation. The viscous stress is taken to be the isotropic viscous stress, $\sig_v \coloneqq \mu(\nabla \u + \nabla \u^{\rm{T}})$, where $\mu$ is the isotropic shear viscosity\footnote{The isotropic viscous stress is a standard modeling choice in the active nematic literature (see Ref.~\cite{diys18}), though this is not a good approximation for many real systems, including in the lyotropic
chromonic LC used in experiments with swimming bacteria~\cite{znnbsls14}.}. Finally, to study active nematics, we consider the standard form of the active stress in the active nematic model \cite{mjrlprs13,diys18} or dilute active suspension model \cite{ss15}, writing $\sig_a:=\alpha (\n\n-\I/2)$, where $\alpha$ is an activity strength ($\alpha<0$ for extensile stresses)\footnote{In the active nematic literature, it is commonly written that $\alpha=-2\zeta q$, where $\zeta$ is an activity parameter and $q$ is an order parameter \cite{diys18}.}.

An evolution equation for the director field is needed to close the system. Many models have been considered for the evolution of the director field, including the Ericksen--Leslie and Beris--Edwards equations \cite{stewart2004}. An important parameter featuring in such theories is the rotational viscosity, $\gamma$, which selects a timescale for relaxation of the director angle field to equilibrium by local rotation \cite{degennes1993}. When $\gamma/ \mu \ll 1$, the director angle rapidly relaxes to the harmonic function satisfying the Robin-type boundary conditions in \eqref{eqn: Theta BC}, and so may be treated as quasi-static \cite{cs25}. We term such a fluid, in which active stress aligned with the director field drives the flow, but the flow field neither advects nor reorients the director field, an elastostatic active nematic (or, in the absence of activity, an elastostatic nematic LC).

The system is made dimensionless by scaling lengths, forces, and velocities upon a characteristic length $L$ (e.g.~the size of an immersed body/inclusion), the Frank elastic constant $K$, and a characteristic velocity $U_0\coloneqq K/(\mu L)$, respectively, and defining dimensionless quantities $\x^*\coloneqq\x/L$, $\u^*\coloneqq \u/U_0$, and so on. Rather than retain these symbols, for the remainder of the paper we drop the asterisks, and all variables are henceforth understood to be the dimensionless counterparts of those already defined above. Momentum balance, Eq.~\eqref{eq: Cauchy}, is then written in dimensionless variables as
\begin{align}\label{eq: Stokes flow}
-\nabla p + \nabla^2 \u + \nabla \cdot\sig_a=\bm{0},
\end{align}
where $\bm\tau = \sig_e +\sig_v+\sig_a$, with the dimensionless stresses given by
\begin{gather}
    \sig_e = \frac{1}{2}|\nabla \theta|^2\I-\nabla \theta\nabla \theta,\qquad
    \sig_v = \nabla \u + \nabla \u^{\rm{T}},\qquad
    \sig_a =  \A\left(\n\n-\frac{1}{2}\I\right).
\end{gather}
The flow field is thus characterized by a single activity parameter (an active Ericksen number),
\begin{equation}\label{eq: Ericksen def}
    \A= \frac{\alpha L^2}{K}\cdot
\end{equation}
The elastostatic assumption requires that $(\gamma/\mu)(1+|\A|) \ll 1$. This limit results in the major simplification included in Eq.~\eqref{eq: Stokes flow} above: the director angle is quasi-static (and harmonic), so $\nabla \cdot \sig_e = \bm{0}$ at each moment in time.

\subsection{Elastic, hydrodynamic, and active surface tractions}
\label{subsec: Surface tractions}
As with the bulk deviatoric stress, we similarly decompose the (dimensionless) traction, $\f$, exerted by the fluid and acting on any immersed or confining body surface into elastic, hydrodynamic, and active components, $\f=\f_e+\f_v+\f_a$, where
\begin{gather}
    \f_e = \nuHat \cdot \sig_e + \partial_s \T_{\text{surf}},\qquad
    \f_v=\nuHat \cdot (- p\I+\sig_v),\qquad
    \f_a=\nuHat \cdot \sig_a.
\end{gather}
Recall that $\nuHat$ is the unit normal vector which points into the fluid. We have introduced here an additional surface stress due to weak (finite-strength) surface anchoring,
\begin{equation}\label{eq:Tsurf}
    \T_{\text{surf}} = \frac{w}{2}\left(\sin^2(\theta - \phi)\sHat + \sin\left[2(\theta - \phi)\right]\nuHat\right),
\end{equation}
(see Refs.~\cite{Virga95,cs24a}). The surface stress scales linearly with a dimensionless anchoring strength, $w\coloneqq L W/K$, and $s$ (now understood to be a dimensionless arclength) traverses an immersed body in the counter-clockwise direction. 

The net force and torque acting on an immersed body requires integration of these surface tractions. Briefly including the possibility of a (dimensionless) force $\F_{\text{ext}}^k$ and torque $\L_{\text{ext}}^k$ acting on the $k^{\rm{th}}$ body, the net force and torque on the body is given by
\begin{gather}\label{eq: tracs}
    \F_{\text{ext}}^k + \int_{\Gamma_k} \f_e+\f_v+\f_a\,\mathrm{ds} = \bm{0},\qquad
    \L_{\text{ext}}^k + \int_{\Gamma_k} (\x-\x_0^k)\times \left(\f_e+\f_v+\f_a\right)\,\mathrm{ds} = \bm{0},  
\end{gather}
where $\x_0^k$ is the body's centroid (geometric center). In this work, we will not consider external forcing (with the exception of a short-range repulsion from walls in some examples). From \eqref{eq: tracs}, the total hydrodynamic force, $\F^k_v$, and torque, $\L^k_v$, on body $k$ must counterbalance the elastic and active forces acting upon it:
\begin{gather}\label{eq: Fv Lv}
    \F^k_v = -\left(\F^k_e+\F^k_a \right), \qquad
    \L^k_v = -\left(\L^k_e+\L^k_a \right),
\end{gather}
where 
\begin{gather}
    \F^k_e = \int_{\Gamma_k}\nuHat \cdot \sig_e \, \mathrm{ds},\qquad \L^k_e =\int_{\Gamma_k}(\x-\x_0^k)  \times \left(\nuHat \cdot \sig_e \right) + \theta_\nu \zHat\, \mathrm{ds},
\end{gather}
are the elastic force and torque, and $\F^k_a= \int_{\Gamma_k} \f_a\,\mathrm{ds}$ and $\L^k_a= \int_{\Gamma_k}\left(\x-\x_0^k\right)\times\f_a\,\mathrm{ds}$ are the active force and torque, on the $k^{\rm{th}}$ body. Here we have used that the  integral of $\partial_s \T_{\text{surf}}$ around a closed contour is  zero, and that
\begin{equation}
    \sHat \times \T_{\text{surf}}  = -\frac{w}{2}\sin\left[2(\theta - \phi)\right] \zHat = 
    - \theta_\nu \zHat.
\end{equation}
Hence, the surface anchoring energy does not produce a net force on the body, but it can produce a net torque. 

\section{Boundary integral formulation}
\label{sec: Boundary integral equations}

\subsection{A boundary integral equation for the quasi-static LC configuration}
\label{sec: BIE-LC}

The director angle, $\theta(\x)$, is quasi-static and harmonic, which lends itself immediately to a boundary integral representation. However, the standard Green's representation fails as soon as any immersed body carries a non-trivial topological charge (see Appendix \ref{sec: Appendix Imcompleteness}). Instead, we pursue a boundary integral equation for the single-valued part of the director angle, $\Theta(\x)$ (see Eq.~\eqref{eq: theta decomposition}). The representation is constructed upon the free-space Green's function, 
\begin{equation}
    G(\x - \y) \coloneqq \frac{1}{2\pi}\log|\x -\y|,
\end{equation}
which satisfies $\nabla^2 G(\x) = \delta(\x)$, where $\delta(\x)$ is the Dirac delta function. We define the single- and double-layer potentials for Laplace's equation \cite{Kress}, with densities $\sigma$ and $\mu$ defined on $\Gamma$, as
\begin{equation}\label{eq: layer potentials}
    \SL[\sigma](\x) \coloneqq \int_{\Gamma} G(\x - \y)\,\sigma(\y)\,\mathrm{ds}_{\y}, \qquad
    \DL[\mu](\x) \coloneqq \int_{\Gamma} \frac{\partial G}{\partial \nu_{\y}}(\x - \y)\,\mu(\y)\,\mathrm{ds}_{\y},
\end{equation}
where $\x$ is the target point, $\y$ is the source point (the subscript on $\mathrm{ds}$ denotes the integration variable), $\nuHat$ is the unit normal pointing into the LC on any boundary, and
\begin{gather}\label{eq: dGdnu}
    \frac{\partial G}{\partial \nu_{\y}}(\x - \y) = \frac{1}{2\pi}\frac{\nuHat(\y) \cdot (\y - \x)}{|\x-\y|^2}\cdot
\end{gather}
A subscript, as in $\SL_{\Gamma_i}$ or $\DL_{\Gamma_i}$, denotes the same integral restricted to the single curve $\Gamma_i$, so that $\SL = \sum_{i}\SL_{\Gamma_i}$ and $\DL = \sum_{i}\DL_{\Gamma_i}$. Since $\Theta$ is harmonic in $\Omega$, Green's third identity \cite{Kress} provides
\begin{equation}\label{eq: bulk BIE}
     \Theta(\x) = \SL[\Theta_\nu](\x) - \DL[\Theta](\x),
    \quad\quad \x \in \Omega,
\end{equation}
where $\Theta_\nu \coloneqq  \nuHat\cdot \nabla \Theta$. This follows upon application of the divergence theorem to the identity $\int_{\Omega \backslash \Omega_\varepsilon} G(\x-\y)\nabla^2\Theta(\y) - \Theta(\y) \nabla^2G(\x - \y) \,\mathrm{dA}_{\y} = 0$, where $\Omega_\varepsilon$ is a ball of radius $\varepsilon$ centered at $\x$, in the limit as $\varepsilon \to 0$.

The single-layer potential is continuous as target points $\x$ approach and cross through a boundary, while the double-layer potential has a jump. In particular, we have that
\begin{gather}\label{eq: theta boundary cut}
   \DL_{\Gamma_k}[1](\x) = \int_{\Gamma_k} \frac{\partial G}{\partial \nu_{\y}}(\x - \y)  \, \mathrm{ds}_{\y} = \begin{cases}0 & \x \in \Omega \\ 1/2 & \x \in \Gamma_k \\ 1 & \x \in \Omega_k \end{cases}
\end{gather}
where $\Omega_k$ denotes the interior of the $k^{\rm{th}}$ body. 

To determine the director angle on the confining surfaces, we take the limit as $\x \to \Gamma$. The double-layer integral over the limiting boundary contributes a constant factor of $\Theta(\x)/2$ \cite{Kress}, and so for a point on a boundary, we have
\begin{gather}\label{eq: theta BIE boundary}
    \frac{1}{2}\Theta(\x) = \SL[\Theta_\nu](\x) - \DL[\Theta](\x),
    \quad\quad \x \in \Gamma.
\end{gather}

If there is no exterior boundary, care must still be taken to handle the limiting behavior of the integral over $\Gamma_0$ as it recedes to infinity. Since $G \sim \log R $ where $R \coloneqq |\x - \y| \to \infty$, generically we have that $\Theta \sim \lambda \log R  + \Theta_\infty +O(1/R)$ for some constants $\lambda$ and $\Theta_\infty$, and we have for a point $\x\in \Omega$ that
\begin{equation}
    \lim_{R \to \infty}\left(\SL_{\Gamma_0}[\Theta_\nu](\x) - \DL_{\Gamma_0}[\Theta](\x)\right) = \Theta_\infty.
\end{equation}
Additionally, assuming $\Theta$ decays to a constant $\Theta_\infty$ (requiring $\lambda=0$) and applying the divergence theorem to $\int_\Omega\nabla^2 
\Theta= 0$ reveals a solvability condition, 
\begin{equation}\label{eqn: integrated moment}
    \sum_{k=1}^N\int_{\Gamma_k}\Theta_\nu(\y) \, \mathrm{ds}_{\y} = 0.
\end{equation}
In this unbounded setting, with $\Gamma = \Gamma_1 \cup \dots \cup \Gamma_N$, the constant $\Theta_\infty$ is carried through \eqref{eq: bulk BIE} and \eqref{eq: theta BIE boundary} as
\begin{align}
    \Theta(\x)& = \SL[\Theta_\nu](\x) - \DL[\Theta](\x) + \Theta_\infty \;\; (\x \in \Omega), \label{eq: theta BIE unbounded}\\
    \frac{1}{2}\Theta(\x) &= \SL[\Theta_\nu](\x) - \DL[\Theta](\x) + \Theta_\infty \;\; (\x \in \Gamma).\label{eq: theta BIE unbounded_2}
\end{align}

It is at this stage that we return to the physical director angle, $\theta$, for which we have the natural boundary conditions in Eq.~\eqref{eqn: Theta BC}: $\partial \theta/\partial \nu = 
(w/2)\sin\left[2(\theta - \phi)\right]$ on all boundaries (here and below, $w=w(\x)$ denotes the anchoring strength on the boundary containing $\x$, which may differ between boundaries). Inserting $\theta = \Theta+\sum_{k} m_k \eta_k$ from \eqref{eq: theta decomposition}, we have 
\begin{gather}\label{eq:RobinBC_on_Theta}
\Theta_\nu(\bm{x}) = \frac{w}{2} \sin[2(\theta - \phi)] -\sum_{k=1}^N m_k \frac{\partial \eta_k(\bm{x})}{\partial\nu} = \mathcal{N}(\Theta) - \mathcal{M},
\end{gather}
where we have defined
\begin{equation}
\mathcal{N}(\Theta) \coloneqq \frac{w}{2} \sin[2(\Theta - \Phi)],\qquad
\mathcal{M}\coloneqq  \sum_{k=1}^Nm_k\frac{\nuHat \cdot \hat{\bm{\eta}}_k(\x)}{|\x - \x_0^k|},
\end{equation}
with\footnote{We have defined $\x^\perp=(x_1, x_2)^\perp \coloneqq  (-x_2, x_1)$.} $\hat{\bm{\eta}}_k(\x) \coloneqq  (\x - \x_0^k)^\perp/|\x - \x_0^k|$, and $\Phi$ is the single-valued part of the boundary tangent angle $\phi$, 
\begin{equation}\label{eq: def Phi}
    \Phi(\x) \coloneqq  \phi(\x) - \sum_{k=1}^Nm_k \eta_k(\x).
\end{equation}

The nonlinear Robin-type boundary condition, \eqref{eq:RobinBC_on_Theta}, is inserted directly into \eqref{eq: theta BIE boundary} to produce a closed system for $\Theta$. For bounded problems,
\begin{equation}\label{eq: theta BIE operator}
    \frac{1}{2}\Theta(\x) + \DL[\Theta](\x) - \SL\left[\mathcal{N}(\Theta)\right](\x) = -\SL\left[\mathcal{M}\right](\x) , \quad \quad \x \in \Gamma,
\end{equation}
a nonlinear second-kind integral equation. For an unbounded domain, \eqref{eq: theta BIE unbounded_2} gives instead
\begin{equation}\label{eq: theta BIE operator unbounded}
    \frac{1}{2}\Theta(\x) + \DL[\Theta](\x) - \SL\left[\mathcal{N}(\Theta)\right](\x) - \Theta_\infty = -\SL\left[\mathcal{M}\right](\x), \quad\quad \x \in \Gamma,
\end{equation}
in which $\Theta_\infty$ is an additional unknown, fixed by the solvability condition \eqref{eqn: integrated moment}. In either setting, after solving for the single-valued part of the solution, $\Theta$, the physical solution is simply reconstructed using the definition, $\theta(\x) = \Theta(\x) + \sum_{k} m_k \eta_k(\x)$.

\subsection{A boundary integral equation for active nematic flows}
\label{subsec: Stokes_BIE}
Given an equilibrium LC configuration, we may compute the accompanying flow in an elastostatic active nematic, satisfying Eq.~\eqref{eq: Stokes flow}, with the no-slip condition assumed on any confining boundaries. Still seeking dimensionality reduction, we here develop a second-kind boundary integral equation for the (dimensionless) fluid velocity field, $\u$, which incorporates the active stress distributed in the fluid. Fundamental solutions of the Stokes equations corresponding to a point force, torque, and symmetric traceless stress at point $\y$, and evaluated at a point $\x$, have components
\begin{subequations}\label{eq: Stokeslet}
\begin{align}
    \Stokeslet_{ij}(\x,\y) &\coloneqq \frac{1}{4\pi}\left(-\log|\x-\y|\delta_{ij} + \frac{(\x-\y)_i(\x-\y)_j}{|\x-\y|^2}\right), \\ 
    \mathcal{R}_i(\x,\y )&\coloneqq \frac{1}{4\pi}\frac{(\x - \y)_i^\perp}{|\x-\y|^2},\\
    \mathcal{T}_{i j k}(\x,\y) &\coloneqq \frac{1}{\pi}\frac{(\x-\y)_i(\x-\y)_j(\x-\y)_k}{|\x-\y|^4},
\end{align}
\end{subequations}
respectively. These are the Stokeslet, rotlet, and stresslet singularities \cite{Pozrikidis_1992}. Following Refs.~\cite{pm87, Pozrikidis_1992}, the velocity field is represented using a completed double-layer formulation,
\begin{equation}\label{eqn: Bulk Stokes Integral Equation}
\begin{split}
    \u(\x) = \int_{\Gamma}\nuHat(\y)\cdot  \bm{\mathcal{T}}(\x,\y)\cdot \q(\y) \, \mathrm{ds}_{\y} + \a(\x) + \c(\x), \;
    \quad \x \in \Omega.
    \end{split}
\end{equation}
Here $\q(\y)$ is an unknown density, to be fixed by boundary conditions (see below). The field $\a(\x)$ represents the free-space flow due to active stresses in the fluid in the absence of boundaries:
\begin{equation}\label{eq: a}
    \a(\x) = \int_{\Omega}\bm{\Stokeslet}(\x,\y)\cdot \F[\theta(\y)] \,\mathrm{dA}_{\y},
\end{equation}
where $\F = \nabla \cdot \sig_a = \A \nabla \cdot (\n \n)$ is the bulk active force density. The flow in \eqref{eq: a} may also be viewed, upon integration by parts, as a summation of symmetric force dipoles which are locally aligned with the LC director field, $\n$, as illustrated in Fig.~\ref{fig: problem_description}. 

Finally, $\c(\x)$ is a completion flow, needed to correct for the deficient range of the double-layer integral operator in \eqref{eqn: Bulk Stokes Integral Equation} \cite{pm87, Pozrikidis_1992}. We take the simple solution of placing Stokeslets and rotlets at the centroids of the $N$ interior boundaries,
\begin{equation}
    \c(\x)  = \sum_{k=1}^N \bm{\Stokeslet}(\x, \x_0^k)\cdot (\F^k_e+\F^k_a)+ \bm{\mathcal{R}}(\x,\x_0^k)\cdot (\L^k_e+\L^k_a),
\end{equation}
using that the hydrodynamic force and torque on body $k$ (denoted by superscript $k$) are equal and opposite to the elastic and active force and torque acting upon it (see \S\ref{subsec: Surface tractions}). 

The unknown density $\q$ in \eqref{eqn: Bulk Stokes Integral Equation} is fixed by the no-slip boundary conditions, which are assumed on each body surface, and on the exterior confining surface if present. Similar to the limiting behavior of the double-layer in \eqref{eq: theta boundary cut}, taking $\x$ to a point on a boundary, we have
\begin{gather}\label{eq: Stokes BIE}
    \frac{1}{2}\q(\x) +\int_{\Gamma}\nuHat(\y)\cdot \bm{\mathcal{T}}(\x,\y)\cdot \q(\y) \;\mathrm{ds}_{\y} 
         + \a(\x) + \c(\x) = 
         \begin{cases} \left(\U^k + \Omega^k (\x - \x_0^k)^\perp\right) & \x \in \Gamma_k, \\
         0 &\x \in \Gamma_0,
         \end{cases}
\end{gather}
where the translational and rotational velocities of body $k$ are denoted  $\U^k$ and $\Omega^k\zHat$, respectively, and the external boundary is assumed to be motionless. The system is closed by requiring
\begin{equation}
       \int_{\Gamma_k} \q(\x) \, \mathrm{ds}_{\x}  = \bm{0},\qquad
        \int_{\Gamma_k} (\x - \x_0^k)^\perp\cdot \q(\x) \, \mathrm{ds}_{\x} = 0,
\end{equation}
on the boundary of each interior body, $\Gamma_k$  (see Ref.~\cite{Pozrikidis_1992}; the two-dimensional mobility problem is also treated in \cite{rg16}).

At this stage, the range of the integral equation \eqref{eq: Stokes BIE} is still incomplete, as it is unable to express solutions which include a net flux through the confining boundary \cite{K&K}. Though these solutions are non-physical, the rank deficiency of the resulting operator is not desirable numerically. Following Refs.~\cite{K&K, Pozrikidis_1992}, we complete the rank of the operator by adding the term
\begin{equation}
    \nuHat(\x) \int_{\Gamma_0}\nuHat(\y) \cdot \q(\y) \, \mathrm{ds}_{\y},
\end{equation}
to the left-hand side of \eqref{eq: Stokes BIE} for the case of $\x \in \Gamma_0$. This sets a gauge for the pressure, which has no dynamical consequences, and renders the linear operator acting on $\q$ invertible.

\subsection{Unconfined 2D elastostatic active nematic flows with a body are logarithmically unbounded}
\label{subsubsec: Active Bulk Forcing}
The presence of a body or inclusion in an elastostatic active nematic in two dimensions, in an infinite domain, introduces a serious problem: the system described above has no solution. The equilibrium director field far from the body or bodies generically decays as $\theta -\theta_\infty=O( 1/|\x|)$ as $|\x|\to \infty$, assuming there are no net torques acting upon them. (If there is a net torque on the system, then $\theta =O(\log|\x|)$, which introduces a more serious problem \cite{cs23}). The active force density, $\F = \A \nabla \cdot (\n \n)$, therefore decays in the far field like $\F =O( \A/|\x|^2)$. Since the Stokeslet in \eqref{eq: Stokeslet} decreases logarithmically, the total active flow in Eq.~\eqref{eq: a} is thus unbounded at infinity. This also has considerable ramifications for real experimental settings, which tend to be confined; namely, very strong dependence on the shape and size of the container. Configurations with sufficient symmetry or cancellation may still result in bounded flows. Such an example is considered later, an infinite fluid with a cylindrical immersed body.

\section{Numerical solution}\label{ref:Numerical solution}

We now describe the numerical solution of the two boundary integral equations of \S\ref{sec: Boundary integral equations}: the nonlinear equation \eqref{eq: theta BIE operator} for the director angle on all boundaries $\Gamma$, followed by the linear system \eqref{eq: Stokes BIE} for the Stokes density and the rigid-body velocities, which also requires the area integral \eqref{eq: a} for the active flow.

\subsection{Boundary discretization}
\label{sec: Discretization}

In this section we aim to develop a Nystr\"om collocation scheme \cite{Kress} for the unknown single-valued angle, $\Theta$, and the stresslet density field, $\q$, along with the unknown body velocities. The unknown fields are represented by their values at the nodes of a boundary discretization, and the boundary integral equations are enforced at the same locations. The director angle $\theta$ and the velocity field $\u$ in the bulk then follow from the integral representations.

The boundary discretization is constructed around surface defects/pseudodefects, where rapid changes in the director angle are expected. These defect positions will eventually be chosen at critical points of the energy, but with iterative relaxation in mind, we here assume that these defect positions are known. A defect location is represented by a jump by $-\pi$ in the surface tangent angle, $\phi$. Between each neighboring defect, the surface is discretized using Chebyshev nodes of the first kind \cite{Boyd}.  For a given boundary, parameterized as $\bm{r}(t) =(x(t), y(t))$  with $t \in [0, 2\pi)$, the segment between defects at stations $t=\gamma_1$ and $t=\gamma_2$ is discretized using $n$ points: $t_0  = \gamma_1$ and
\begin{equation}
    t_i = \frac{\gamma_1 + \gamma_2}{2} - \frac{\gamma_2 - \gamma_1}{2}\cos\left(\frac{(2i-1) \pi}{2(n - 1)}\right), \quad i \in \{1,2,\dots, n-1\}.
\end{equation}

The clustering of gridpoints near the defects supports the resolution of the boundary layer, which from \eqref{eqn: Theta BC} scales as $O(1/w)$ as $w \to \infty$.  We refer to the collection of all such Chebyshev grids between defects on a boundary as its piecewise Chebyshev grid. In the special case of no surface defects/pseudodefects (i.e.~$m=1$), a uniform discretization is used instead.

\subsection{Integrating the layer potentials}\label{sec: Boundary quadrature}
For target points on a boundary, $\x \in \Gamma_i$, to compute the single-layer integral in \eqref{eq: layer potentials} we use singularity subtraction, writing
\begin{gather}\label{eq: singularity subtraction BIE nonlinear}
    \SL_{\Gamma_i}[\sigma](\x) = \int_{\Gamma_i} G(\x - \y)\left[\sigma(\y) - \sigma(\x)\right]\,\mathrm{ds}_{\y} + \sigma(\x)\, \SL_{\Gamma_i}[1](\x).
\end{gather}

The first integral in \eqref{eq: singularity subtraction BIE nonlinear} is computed by first writing $\mathrm{ds}_{\y}=|\bm{r}'(t)|\,\mathrm{dt}$, and applying the composite trapezoidal rule, which is second-order accurate in the diameter of the boundary grid (defined as the length of the largest panel on the boundary). Higher-order treatments of the logarithmic singularity are also available, including graded meshes \cite{Kress1990}, hybrid Gauss--trapezoidal rules \cite{Alpert1999}, and other high-order Nystr\"om discretizations \cite{HaoBarnett2012}. A technique for computing the second integral, $\SL_{\Gamma_i}[1](\x)$, will be given in \S\ref{sec: Linearization and the logarithmic kernel}.

The double-layer kernel, \eqref{eq: dGdnu} is not singular, so integrals involving the double layer,  $\DL$ (e.g.~\eqref{eq: theta BIE boundary}) are also treated with a composite trapezoidal rule on a nonuniform grid. To achieve second-order accuracy, the quadrature weight at the target point incorporates the limiting local behavior, $\partial G/\partial \nu(\y)\to  \kappa(\y)/4\pi$ as $\y\to\x$, where $\kappa=-\nuHat\cdot \partial_s \sHat$ is the curvature. The double-layer potential in the viscous flow problem, $\nuHat(\y)\cdot  \bm{\mathcal{T}}(\x,\y)$ in Eq.~\eqref{eqn: Bulk Stokes Integral Equation} is finite (with a jump) near the target point, and so is similarly handled with a trapezoidal quadrature scheme, incorporating the limiting local behavior $\nuHat\cdot  \bm{\mathcal{T}}\to -(\kappa/2\pi)\hat{\s}\hat{\s}$ as $\y \to \x$.

For points $\x \in \Omega$, the fluid domain, a fixed quadrature rule
applied to the integrals in \eqref{eq: bulk BIE} and $\eqref{eqn: Bulk Stokes Integral Equation}$ is inaccurate for target points $\x$ near boundaries \cite{Barnett2014LayerPotential}.
Instead, a spectrally accurate close evaluation scheme \cite{Helsing2008,Barnett2014}, implemented in the pyBIE2D library \cite{pyBIE2DGit}, is used to evaluate
$\theta$, $\nabla \theta$, and the velocity field, $\u$, near boundaries. The method relies on the global
periodic trapezoidal rule, requiring boundary data at nodes equispaced in $t$ on which it
performs fast Fourier transform (FFT) based spectral differentiation and a product quadrature for the logarithmic kernel (similar to the scheme of Kress \cite{Kress1991}).
Therefore, after the director angle is obtained on the piecewise Chebyshev grid described in \S\ref{sec: Discretization}, its values are communicated to a uniform surface grid using a discrete
Chebyshev transform. The unknown density $\q$ in the Stokes problem is then determined on the uniform boundary grid, and finally, the velocity field in the fluid domain is similarly computed using the same close evaluation scheme. For points sufficiently far from any boundary, $\theta$, $\nabla \theta$, and $\u$ are rapidly computed using the Fast Multipole Method (FMM) \cite{Greengard1987} in the pyBIE2D library.

\subsection{Computing the bulk active flow}\label{sec: bulk active flow}
The final integral that must be computed, at least for problems involving a bulk active stress, is the area integral $\a(\x)$ in \eqref{eq: a}. This integral is computed on a triangulated grid in the fluid domain, generated using the mesh generator Gmsh \cite{geuzaine2009gmsh}. Neither the director angle, $\theta$, nor the fluid velocity, $\u$, are treated as unknowns in the fluid domain. The mesh does not introduce a large system of equations to solve, it merely facilitates the computation of the area integral, performed once for each body and defect configuration.

We first tackle this integral in the setting of a confined fluid domain. Since the Stokeslet, \eqref{eq: Stokeslet}, has a logarithmic singularity, we again use singularity subtraction, writing
\begin{equation}\label{eq: a singularity subtraction}
    \a(\x) = \int_\Omega \bm{\Stokeslet}(\x, \y) \cdot \left(\F[\theta(\y)] - 
    \F[\theta(\x)]\right) \,\mathrm{dA}_{\y}  + \left(\int_\Omega\bm{\Stokeslet}(\x, \y) \,\mathrm{dA}_{\y}\right)\cdot \F[\theta(\x)],
\end{equation}
where $\theta(\x)$ is computed on the area grid as described in the previous section.

The first integral in \eqref{eq: a singularity subtraction} is computed using six point Gaussian quadrature on each triangle in the area mesh, which for smooth integrands is accurate to $O(h^5)$, where $h$ is the triangle diameter (the length of the longest edge) \cite{solin2003higher}. For large anchoring strengths, $w$, care needs to be taken to adequately resolve contributions to the bulk flow from the boundary region near surface defects/pseudodefects which scale in length as $O(1/w)$ as $w\to \infty$ (via \eqref{eqn: Theta BC}), and in area as $O(1/w^2)$. Then, so long as the mesh resolves the boundary layer ($hw \ll 1$), the quadrature error induced at a target point $\x$ is dominated by the local truncation error produced from near-field interactions, resulting in an error of size $O(w^2h^3)$.

To compute the second integral in \eqref{eq: a singularity subtraction}, the Stokeslet is written in terms of derivatives of a biharmonic function: $\bm{\Stokeslet}(\x,\y) = \nabla_{\y}^2 H\,\I-\nabla_{\y} \nabla_{\y} H$, where $\I$ is the identity operator and $H\coloneqq(\rho^2/8\pi)(3/2-\log\rho)$, with $\rho \coloneqq  |\x - \y|$  \cite{Pozrikidis_1992}. Then, by the divergence theorem,
\begin{gather}\label{eq: Stokeslet area identity}
\int_{\Omega} \bm{\Stokeslet}(\x,\y)\,\mathrm{dA}_{\y} =-\int_{\Gamma}(\nuHat\cdot \nabla_{\y} H)\I- \nuHat \nabla_{\y}H\,\mathrm{ds}_{\y}=-\frac{1}{4\pi}\int_{\Gamma}(\log|\x-\y| - 1)\left[\nuHat\cdot (\x-\y)\I- \nuHat (\x-\y) \right]\, \mathrm{ds}_{\y}.
\end{gather}

The integrand above is continuous and is computed with third-order accuracy on the boundary using a trapezoidal rule on the uniform grid (owing to the local behavior $s\log|s|$, for $s$ the arclength separation as $\y \to \x$) \cite{si88}. 

For problems with unbounded fluid volumes, we instead partition the fluid domain as $\Omega = \Omega_R \cup (\Omega \backslash \Omega_R)$, where $\Omega_R = \Omega \cap \{|\x| < R\}$ is the part of the fluid inside a circle $C_R$ of radius $R$, centered at the origin and enclosing all immersed bodies, and we write
\begin{equation}\label{eq: a split}
    \a(\x) = \int_{\Omega_R}\bm{\Stokeslet}(\x,\y)\cdot \F(\y) \,\mathrm{dA}_{\y} + \int_{\Omega \backslash \Omega_R}\bm{\Stokeslet}(\x,\y)\cdot \F(\y) \,\mathrm{dA}_{\y}.
\end{equation}
The first integral is handled via mesh generation and singularity subtraction, as in \eqref{eq: a singularity subtraction} with $\Omega$ replaced by $\Omega_R$. The boundary of $\Omega_R$ now includes $C_R$, so the identity \eqref{eq: Stokeslet area identity} acquires a contribution from that circle. This contribution is the integral of the Stokeslet over the full disc $|\y| < R$, which is available in closed form, so that for $|\x| < R$,
\begin{equation}\label{eq: Stokeslet area identity unbounded}
    \int_{\Omega_R} \bm{\Stokeslet}(\x,\y)\,\mathrm{dA}_{\y} = -\frac{1}{4\pi}\int_{\Gamma} \left(\log|\x - \y| - 1\right)\left[\nuHat\cdot(\x - \y)\I - \nuHat(\x - \y)\right]\mathrm{ds}_{\y}
    + \left[\frac{R^2}{4}\left(1 - \log R\right) - \frac{3|\x|^2}{16}\right]\I + \frac{\x\x}{8}.
\end{equation}

To estimate the second integral in \eqref{eq: a split}, we take advantage of the rapid decay of the director angle $\theta$ far away from the immersed bodies, and work in polar coordinates, $(r,\eta)$, centered at the origin. For large radial distance $r$, since $\theta$ is harmonic, we can write (for settings in which the infinite domain problem has a solution, cf.~\S\ref{subsubsec: Active Bulk Forcing}) it as
\begin{equation}
    \theta(r, \eta) = \theta_\infty  + \frac{a_2 \cos[2(\eta - \theta_\infty)] + b_2 \sin[2(\eta - \theta_\infty)]}{r^2} + O(1/r^3),
\end{equation}
as $r\to \infty$, for some constants $(\theta_\infty,a_2,b_2)$, which are determined by Fourier projection on $C_R$. Under this expansion, the active forcing is of the form
\begin{equation}
\F(r, \eta) = -\frac{2\A}{r^3}
    \begin{bmatrix}  a_2 \sin \chi-b_2 \cos \chi  \\
    a_2 \cos \chi + b_2 \sin\chi
    \end{bmatrix}+O(1/r^4),
\end{equation}
as $r\to \infty$, with $\chi \coloneqq  3\eta - 4\theta_\infty$. Inserting this approximation into \eqref{eq: a split}, with
$\x = |\x|(\cos\eta_0, \sin\eta_0 )$ and $\chi_0 \coloneqq  3\eta_0 - 4\theta_\infty$,
we obtain
\begin{equation}
     \int_{\Omega \backslash \Omega_R}\Stokeslet_{ij}(\x,\y)\F_j(\y) \,\mathrm{dA}_{\y}
    = -\frac{\A|\x|^3}{24 R^4}
    \begin{bmatrix}  a_2 \sin \chi_0- b_2 \cos \chi_0 \\
    a_2 \cos \chi_0 + b_2 \sin\chi_0
    \end{bmatrix} 
    + O\bigg(\frac{|\x|^4}{R^6},\frac{|\x|}{R^4},\frac{\log R}{R^4}\bigg).
\end{equation}
The inclusion of this approximation to the far-field flow reduces the error when $\x$ lies near the edge of the computational domain, $|\x| \sim 
R$, from $O(1/R)$ to $O(1/R^2)$. For $\x$ near the confined bodies, $|\x| = O(1)$, 
the resulting error is $O(\log R/R^4)$.

\subsection{Computing body forces and torques}\label{sec: Computing Fv}

Problems with freely moving bodies require computation of the total hydrodynamic forces and torques on each body, \eqref{eq: Fv Lv}. These are computed via the total elastic and active forces and torques acting upon them, which depend on the director angle $\theta$, and $\nabla \theta$, on each body's surface, which is most conveniently written in terms of the surface tangent and normal directions, $\nabla \theta = \theta_s \sHat + \theta_{\nu}\nuHat$.
The normal derivative, $\theta_{\nu}$, is given in terms of the director angle from the boundary condition, \eqref{eqn: Theta BC}, and the arclength derivative, $\theta_s$, is 
numerically computed using a second-order accurate finite difference scheme on the single-valued part, $\Theta$, and an analytical form for the multivalued part, $\eta_k$, in \eqref{eq: theta decomposition}. The elastic and active forces are then computed using a second-order accurate trapezoidal rule on the piecewise Chebyshev grid.

\subsection{Iterative solution of the nonlinear boundary integral equation for $\Theta$}
\label{subsubsec: LC Configuration BIEs}
The nonlinear integral equation for the single-valued part of the director angle, $\Theta$, in \eqref{eq: theta BIE operator}, is solved using a Jacobian-free Newton--Krylov scheme \cite{Knoll2004}. The desired boundary data on the combined, piecewise Chebyshev grid is denoted by $\Theta_i \coloneqq  \Theta(t_i)$, where $t_i \in \Gamma$, the complete discretization of all boundaries together. These desired values are expressed as a single unknown vector, $\bm{\Theta}$. From \eqref{eq: theta BIE operator}, we introduce the function $\bm{\mathcal{F}}(\bm{\Theta})$ with elements
\begin{equation}\label{eq: Fi}
    \mathcal{F}_i = \frac{1}{2}\Theta_i + \DL[\Theta](\x_i) - \SL[\Theta_\nu](\x_i),
\end{equation}
where $\x_i = \r(t_i)$ are the gridpoints in the discretization, and $\Theta_\nu = \mathcal{N}(\Theta)-\mathcal{M}$ is given in \eqref{eq:RobinBC_on_Theta}. For unbounded domains, following \eqref{eq: theta BIE operator unbounded}, the residual is instead
\begin{equation}
    \mathcal{F}_i = \frac{1}{2}\Theta_i + \DL[\Theta](\x_i) - \SL[\Theta_\nu](\x_i) - \Theta_\infty,
\end{equation}
the far-field angle $\Theta_\infty$ is appended to $\BTheta$ as one additional unknown, and the system is closed with one additional equation, the discretized solvability condition \eqref{eqn: integrated moment}: $\sum_{k=1}^N \int_{\Gamma_k} \Theta_\nu \,\mathrm{ds} = 0$.

We compute the above with the quadrature and singularity subtraction methods presented in \S\ref{sec: Discretization}-\ref{sec: bulk active flow}.
A sequence of iterates, $\BTheta^{(k)}$ is advanced using a standard Newton--Krylov method:
\begin{equation}
    \BTheta^{(k+1)} = \BTheta^{(k)} + \delta\BTheta^{(k)}.
\end{equation}
where
\begin{equation}
     \delta\BTheta^{(k)} = - \mathbf{J}\left(\BTheta^{(k)}\right)^{-1}\bm{\mathcal{F}}\left(\BTheta^{(k)}\right),
\end{equation}
and $\mathbf{J} \coloneqq \partial\bm{\mathcal{F}}/\partial\BTheta$ is the Jacobian matrix. Rather than computing and updating 
$\mathbf{J}$, we can note that for small $\varepsilon$, 
\begin{equation}
    \bm{\mathcal{F}}(\BTheta^{(k)} + \varepsilon \delta\BTheta^{(k)}) \approx \bm{\mathcal{F}}(\BTheta^{(k)}) 
    + \varepsilon\mathbf{J}(\BTheta^{(k)})\,\delta\BTheta^{(k)}, 
\end{equation}
so that 
\begin{equation}\label{eq: Jacobian approximation}
    \mathbf{J}\left(\BTheta^{(k)}\right)\delta\BTheta^{(k)} \approx \frac{ \bm{\mathcal{F}}(\BTheta^{(k)} + \varepsilon \delta\BTheta^{(k)}) -  \bm{\mathcal{F}}(\BTheta^{(k)} - \varepsilon \delta\BTheta^{(k)})}{2\varepsilon}.
 \end{equation}
Fixing $\varepsilon = 10^{-6}$, the above is solved using GMRES (the generalized minimal residual method) \cite{SaadSchultz1986}. Iteration proceeds via the above relaxation process for $\BTheta $ until $||\bm{\mathcal{F}}(\BTheta)||_2 \leq 10^{-6}$. The convergence of GMRES is substantially accelerated with the incorporation of a preconditioner, which we describe next. 

\subsection{A linear approximation}
\label{sec: Linearization and the logarithmic kernel}

A natural preconditioner for the GMRES iteration in the fully nonlinear system represented by \eqref{eq: Fi} is to solve the identical problem for the director angle, but replacing the nonlinear boundary condition in \eqref{eqn: Theta BC} by the linear Robin boundary condition, $\theta_\nu = w(\theta-\phi)$. This preconditioner is effective when $\theta$ does not deviate strongly from $\phi$, which occurs at large anchoring strengths, but is also effective when the anchoring strength is small, when the nonlinearity is of diminishing importance. Solving the linear problem for $\theta$ also provides a rapid and often very good initial guess for the iterative solution of the nonlinear problem.

We denote by $\Theta^L$ the solution to the problem for $\Theta$ corresponding to the linearized boundary condition. Inserting the boundary condition for the physical director angle, $\theta$, and using the definitions in \eqref{eq: theta decomposition} and \eqref{eq: def Phi}, we have 
\begin{gather}
\Theta^L_\nu(\x) = w\left[\Theta(\x) - \Phi(\x)\right] - \sum_{k=1}^Nm_k\frac{\nuHat \cdot \hat{\bm{\eta}}_k(\x)}{|\x - \x_0^k|}.
\end{gather}
Inserting $\Theta^L_\nu$ into $\eqref{eq: singularity subtraction BIE nonlinear}$ provides 
\begin{gather}\label{eq: theta BIE boundary linear}
    \SL_{\Gamma_i}[\Theta^L_\nu](\x) = w\int_{\Gamma_i} G(\x - \y)\left[\Theta(\y) - \Theta(\x)\right]\, \mathrm{ds}_{\y} - \SL_{\Gamma_i}[g](\x) + w\,\Theta(\x)\,\SL_{\Gamma_i}[1](\x),
\end{gather}
where 
\begin{gather}
    g(\x) \coloneqq w\Phi(\x) +  \sum_{k=1}^Nm_k\frac{\nuHat \cdot \hat{\bm{\eta}}_k(\x)}{|\x - \x_0^k|}.
\end{gather}
With $w$ and $g$ defined on each boundary in $\Gamma$, the linearized problem is the linear second-kind integral equation
\begin{equation}\label{eq: theta BIE linear operator}
    \frac{1}{2}\Theta(\x) + \DL[\Theta](\x) - \SL[w\Theta](\x) = -\SL[g](\x), \quad\quad \x \in \Gamma.
\end{equation}

The last two terms in \eqref{eq: theta BIE boundary linear} and the last term in the nonlinear case \eqref{eq: singularity subtraction BIE nonlinear} need only be computed once for a given body and defect configuration. However, since $g$ is discontinuous at the defects, care is still required to compute this integral accurately. For a given target point, $\x = \bm{r}(t^*)$ on $\Gamma_i$, we define $d(t) \coloneqq |\bm{r}(t) - \bm{r}
(t^*)|$ and  $\tilde{g}(t) \coloneqq g(\bm{r}(t))|\bm{r}'(t)|$. Integrating between two successive defects at $t=\gamma_1$ and $t=\gamma_2$ (as in \S\ref{sec: Discretization}) with
$\beta \coloneqq  t - t^*$, we find that
\begin{equation}\label{eq: log integration}
\begin{split}
    \int_{\gamma_1}^{\gamma_2}\log[d(t)]\tilde{g}(t) \, \mathrm{dt} &=  \sin\beta\cos\beta\log[d(t)] \tilde{g}(t)\bigg|_{\gamma_1^+}^{\gamma_2^-}\\
    &+  
    \int_{\gamma_1}^{\gamma_2}2\sin^2\beta\log[d(t)] \tilde{g}(t)
    - \sin\beta\cos\beta\left(\frac{d'(t)}{d(t)} \tilde{g}(t) +
    \log[d(t)] \tilde{g}'(t)\right) \, \mathrm{dt},
    \end{split}
\end{equation}
where $\gamma^{\pm}$ indicates a limit to $\gamma$ from the right/left. Here we have leveraged the product rule with a useful test function that vanishes at the test point,  $t=t^*$,
\begin{equation}\label{eq: log integration identity}
\begin{split}
\d_t\left[\sin\beta\cos\beta 
    \log[d(t)] \tilde{g}(t)\right] &= \left(1 - 2\sin^2\beta\right) \log[d(t)] \tilde{g}(t)
    + \sin\beta\cos\beta\left(\frac{d'(t)}{d(t)} \tilde{g}(t) +
    \log[d(t)] \tilde{g}'(t)\right).
    \end{split}
\end{equation}
The formulation in $\eqref{eq: log integration}$ replaces the logarithmically singular kernel with an equivalent, continuous expression that can be computed with the standard composite trapezoid rule on the piecewise Chebyshev grid.  

\subsection{Topological defect/pseudodefect positioning}
\label{subsec: Defect placement}
Surface defects are not pinned in this work. Instead, their locations appear where the  Dirichlet energy, \eqref{eq: Dirichlet energy}, plus the anchoring energy, \eqref{eq: E_W}, is stationary (i.e. by the solution to the fully nonlinear problem, \eqref{eq: theta BIE operator}). These solutions are expected to be energy minimizing, but an initial seed near a saddle point can result in the nonlinear solver converging to that solution, for which the energy is only stationary, not minimal.

The linear problem in \S\ref{sec: Linearization and the logarithmic kernel}, which ideally provides a good initial estimate for the nonlinear solver, requires a specification of the defect locations. This choice also sets the piecewise Chebyshev grid. In this paper, these locations are chosen heuristically, as described in each example problem. They are generally placed near sharp corners \cite{cs23}, or where the director field is expected to align with the surface normal direction. If the surface is under-resolved however, the defects may not be properly mobile in the relaxation of the nonlinear problem. In particular, the surface grid ultimately needs to resolve a boundary layer of size $O(1/w)$ at the final defect locations.

The number of surface defects on a body, and their charge, is a question of global energy optimization, rather than local optimization. In this work we specify the number and type of defects in each example problem to come.

\subsection{Summary of computational complexity}\label{sec: accuracy and complexity}

To briefly summarize the computational costs of the algorithm above, consider a problem with $N_\Gamma$ surface gridpoints on each of $M$ bodies (denoted $N$ elsewhere; changed here to avoid the product $N N_\Gamma$), and thus $M N_\Gamma$ unknown surface director angles. The GMRES iteration of the Newton--Krylov scheme costs $O((MN_\Gamma)^2 p)$ floating point operations (FLOPs), where $p\approx 5$ with the preconditioning given in \S\ref{sec: Linearization and the logarithmic kernel} (the evaluation of $\bm{\mathcal{F}}$ in \eqref{eq: Fi} requires $O((MN_\Gamma)^2)$ FLOPs). If there is no active stress, $\A=0$, then solving for the boundary data $\q$ in the Stokes flow problem, \eqref{eq: Stokes BIE}, similarly requires $O((MN_\Gamma)^2)$ FLOPs. If $\A\neq 0$, evaluating the director field at $N_\Omega$ quadrature points in the fluid requires $O(MN_\Gamma+N_\Omega)$ FLOPs using the FMM \cite{cgr88}, so the total additional cost of computing $\a(\x)$ for every $x\in \Gamma$ is $O(MN_\Gamma(MN_\Gamma+N_\Omega))$. Generally, we have $MN_\Gamma \ll N_\Omega$. A characteristic number of surface gridpoints is on the scale of $N_\Gamma=50-500$ points per body, while $N_\Omega \approx 10^4$ to achieve accuracy comparable to the rest of the algorithm. The total algorithm costs are thus dominated by $O((MN_\Gamma)^2)$ costs for problems with no active stress, and $O(M N_\Gamma N_\Omega)$ costs for those with an active stress. Convergence tests are included in \S\ref{subsec: A single cylinder} and Appendix \ref{sec: convergence tests}. 

\section{Examples}
\label{sec: Examples}

\subsection{Comparison with an exact solution: a single cylinder in an unbounded domain}
\label{subsec: A single cylinder}

\begin{figure}
    \centering
    \includegraphics[width=0.8\linewidth]{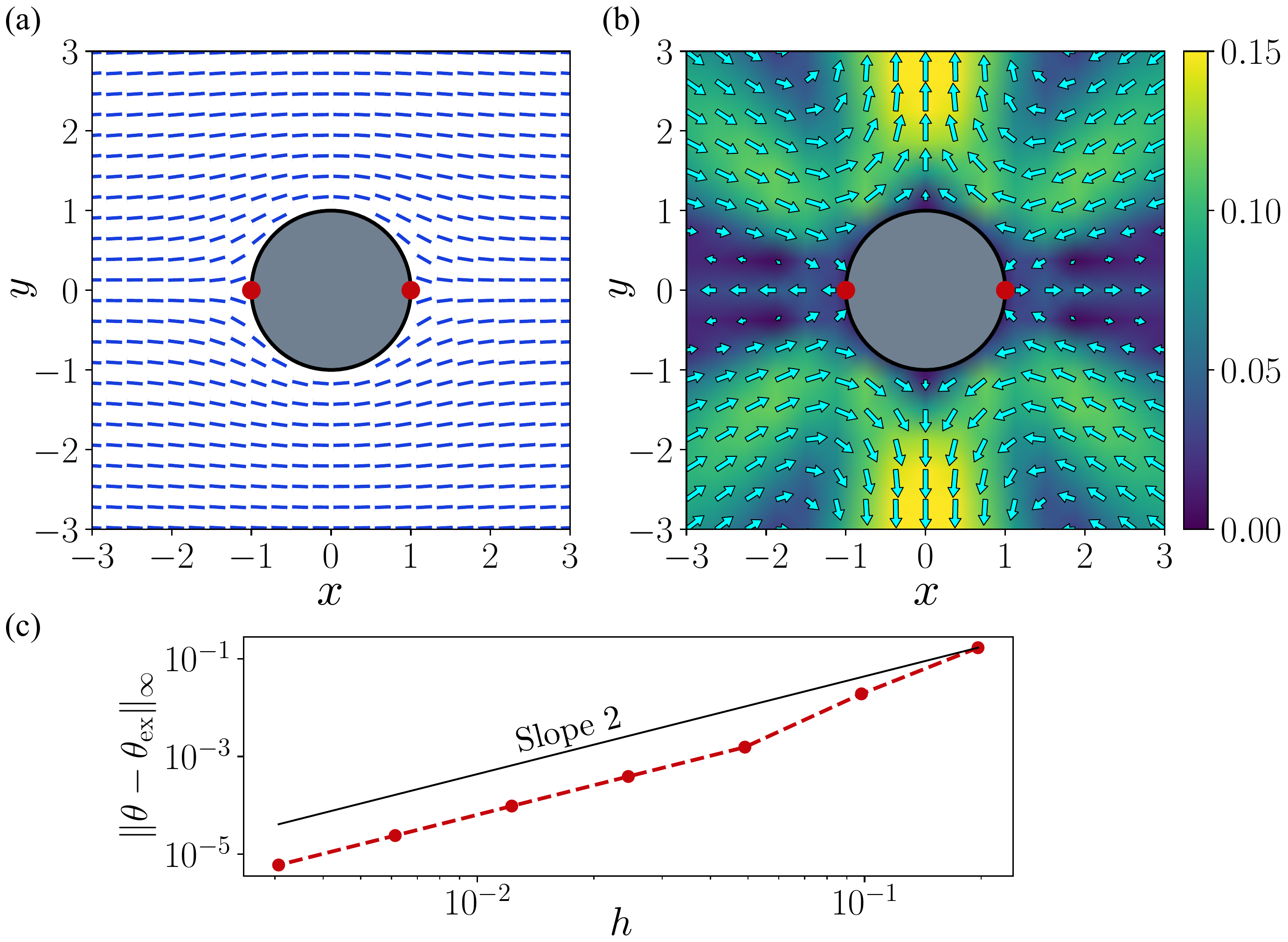}
    \caption{A unit cylinder in an unbounded LC. (a) The LC director field, with tangential anchoring 
    strength $w=10$. Red dots correspond to the locations of the $-1$ surface defects (pseudodefects). (b) The activity-driven velocity field, for extensile stress with activity parameter $\A=-2$. 
    Cyan arrows show the flow direction, and the color field denotes the local fluid speed, $\|\bm{u}\|_2$. (c) A comparison of the computed and exact director angles in the $L^{\infty}$ norm, as a function of the surface grid diameter (the maximum grid-spacing on the boundary, $h=\max_i h_i$).}
    \label{fig: one_cylinder}
\end{figure}

In this section we apply the numerical method to study the director angle, flow field, and body dynamics, to a selection of sample problems. As a first example, we consider a cylindrical body of unit dimensionless radius, placed in a nematic LC whose director angle tends towards $\theta\to 0$ as $|\x|\to \infty$. Figure~\ref{fig: one_cylinder}(a) shows the computed director field in the case that the body has zero topological charge, and a fairly large tangential anchoring strength, $w = 10$, using $N_\Gamma=64$ surface gridpoints. Since the charge is zero, the surface carries two $-1$ surface defects (pseudodefects), shown as red circles, selected so that the energy is stationary (in this case minimized; see \S\ref{subsec: Defect placement}). The director field lies nearly tangent to the surface at all points save for the defects, and decays as $1/r^2$ away from the body. The problem is rotationally symmetric, and any rotation of the solution shown is also a solution.

The solution in this case has an analytical form for all anchoring strengths, $\theta_{\mathrm{ex}}=-\mathrm{arg}[1-\rho(w)^2/z^2]$, where $z=x+iy$ and $\rho(w)=(\sqrt{1+4/w^2}-2/w)^{1/2}$ \cite{cs25}. The maximum error between the computed and exact solutions in the fluid bulk is shown as a dashed curve in Figure~\ref{fig: one_cylinder}(c) as a function of the largest surface grid spacing. A solid line with slope 2 is included, consistent with the expected second-order accuracy. To achieve accuracy to within $1\%$ of the exact solution requires $N_{\Gamma}=122$ surface points, taking $0.03$s on a standard laptop computer. Additional convergence tests are included in Appendix \ref{sec: convergence tests}. 

Figure~\ref{fig: one_cylinder}(b) shows the activity-driven velocity field for the same director field and  activity parameter $\A = -2$ (extensile stress). The radius of the virtual outer boundary, $C_R$, as discussed in \S\ref{sec: bulk active flow}, is taken to be $R=5$, and $N_{\Omega}=24,000$ mesh points are used to achieve accuracy to within $1\%$ as above. The time cost to solve for $\theta$ and $\q$ on the boundary was $1.1$s, which included producing the area grid, the overhead of setting up the FMM quad-tree, computing surface forces, and integrating the volume potential, \eqref{eq: a}.

Far from the body, the flow field is that of a force dipole and quadrupole \cite{cs25}. An additional color field is included, which shows the velocity magnitude. For extensile activity, bent regions drive a flow opposite to their curvature, the basis of the active bend instability \cite{sr02}. The bent regions above and below the cylinder thus drive large plumes away from the cylinder along the $y$-axis. Mass conservation requires a counter-flow, and so fluid is shuttled back towards the cylinder along the angles $\pm \pi/4$ and $\pm 3\pi/4$ in the xy-plane. In the elastostatic active regime, the velocity field scales linearly with $\A$. Hence, if the active stress is instead contractile, setting $\A=2$, the velocity field in Fig.~\ref{fig: one_cylinder}b  simply changes sign everywhere. 

\subsection{Confinement-induced dynamics: a cylindrical body in a cylindrical container}
\label{subsec: Offset confined cylinder}

\begin{figure}
    \centering
    \includegraphics[width=0.8\linewidth]{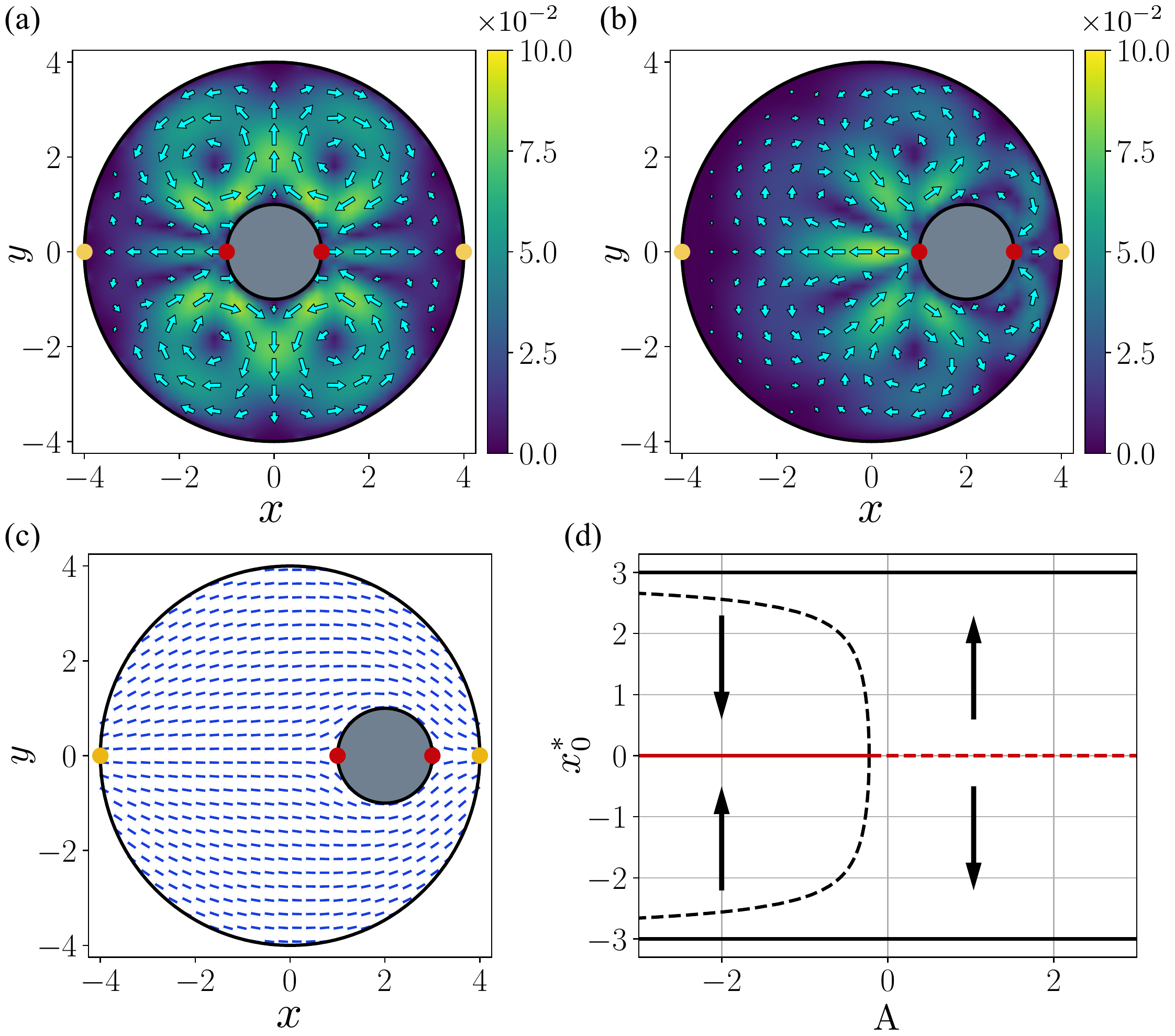}
    \caption{A single confined cylinder. (a,b) The activity-driven velocity field corresponding to horizontal displacements $x_0 = 0$ and $x_0=2$ of the confined cylinder with extensile activity, $\A = -2$, and anchoring strengths $w = 10$ and $w=1$ on the internal and external boundary, respectively. (c) The LC director field corresponding to the displaced cylinder in (b). Red/yellow dots again show the locations of the $-1$/$+1$ surface defects, respectively.
    (d) A bifurcation diagram, showing the equilibrium horizontal displacement $x_0^*$ of the cylinder's center as a function of $\A$, for the same anchoring strengths as in (a,b). Dashed and solid lines correspond to unstable and stable fixed points. A subcritical pitchfork bifurcation occurs at $(\A,x_0^*)\approx (-0.2,0)$.}
    \label{fig: one_confined_cylinder}
\end{figure}

For a second example, we introduce an outer cylindrical boundary. Figure~\ref{fig: one_confined_cylinder}(a) shows the resulting velocity field due to a single cylindrical body of unit radius confined by a cylinder of radius four, centered at the origin. The flow is again driven by an active extensile stress with $\A=-2$. Tangential anchoring is assumed on both surfaces, with strengths $w=10$ and $w=1$ on the inner and outer boundaries, respectively. The symmetry of the flow results in zero net force and torque on the inner cylinder, and thus there is no rigid body translation or rotation. The local structure of the LC configuration and velocity field are retained from that seen in the unconstrained case, Fig.~\ref{fig: one_cylinder}(a). But the confining boundary, on which the no-slip velocity boundary condition is imposed, restricts the extent of the plumes, turning the flow inwards and creating four vortices.

Figure~\ref{fig: one_confined_cylinder}(b) shows the instantaneous flow for an inner cylinder with centroid position $\x_0 = 2\hat{\x}$. The corresponding LC director field is shown in \ref{fig: one_confined_cylinder}(c). The total elastic force on the confined cylinder acts in the direction of the nearest outer defect, consistent with
the attraction between oppositely signed defects \cite{vg16,ts17,hs20,miyazako2025defect}. 

The competition between the total elastic force, and the effects of activity, determines the fixed points of the inner body, denoted by $\x_0^*=x_0^*\hat{\x}$, and the stability of those fixed points. Since the body velocity is linear in the activity parameter, $\A$ (via \eqref{eqn: Bulk Stokes Integral Equation} and \eqref{eq: Stokes BIE}), for a given centroid position, $x_0\hat{\x}$, the horizontal body velocity may be decomposed into contributions from LC elasticity and from the effects (both direct, via the active traction $\f_a$, and indirect, via the additional hydrodynamic stresses, $\f_v$) of activity: $U(x_0) = U_\text{elastic}(x_0) + \A U_\text{active}(x_0)$. Solving the problem twice, once with no activity and once with unit activity, thus allows for rapid determination of the activity $\A$ that results in zero velocity for a given position $x_0$.

A bifurcation diagram is provided in Fig.~\ref{fig: one_confined_cylinder}(d), which shows the possible fixed points for different activity parameters, $\A$. For $\A\geq 0$, the origin is an unstable fixed point. Any perturbation of the confined cylinder from the origin prompts the elastic attraction of the opposite-charged defect pairs, pulling the cylinder to the nearest wall, and contractile activity only enhances this instability. In this case, the only stable positions are when the inner cylinder collides with the outer boundary. 

Extensile activity instead tends to stabilize the origin. A subcritical pitchfork bifurcation is observed near $\A \approx -0.2$, below which the origin becomes stable. The two unstable equilibria of the pitchfork show that for a displaced cylinder sufficiently close to 
the outer boundary, the attraction of the $\pm1$ defect pair overcomes the active force and draws the body inexorably to the wall. 

It is natural to inquire about the stability of the body to vertical perturbations. Numerical evidence suggests that when the body is moved upward, the energy-stationary solution selects the symmetric configuration, like that shown in Fig.~\ref{fig: one_confined_cylinder}(b), rotated so that the defects remain collinear along the line of centers between the inner and outer circular bodies. Away from the origin, the body is thus expected to be neutrally stable to azimuthal centroid perturbations. This rotational symmetry, however, invites a jump in the defect positions  when the body's position is perturbed away from the origin. The origin is thus unstable to perturbations in any direction for $\A\gtrsim -0.2$, and the cylinder will move towards the wall in the perturbed direction (and stable to perturbations in any direction for $\A \lesssim -0.2$). With the inclusion of rotational viscosity, however, defect motion is not instantaneous, and the question of stability remains intriguing.

\subsection{Geometric asymmetry: a rounded triangular body}
\label{subsec: Offset confined triangular cylinder}

\begin{figure}
\centering
\includegraphics[width=0.8\linewidth]{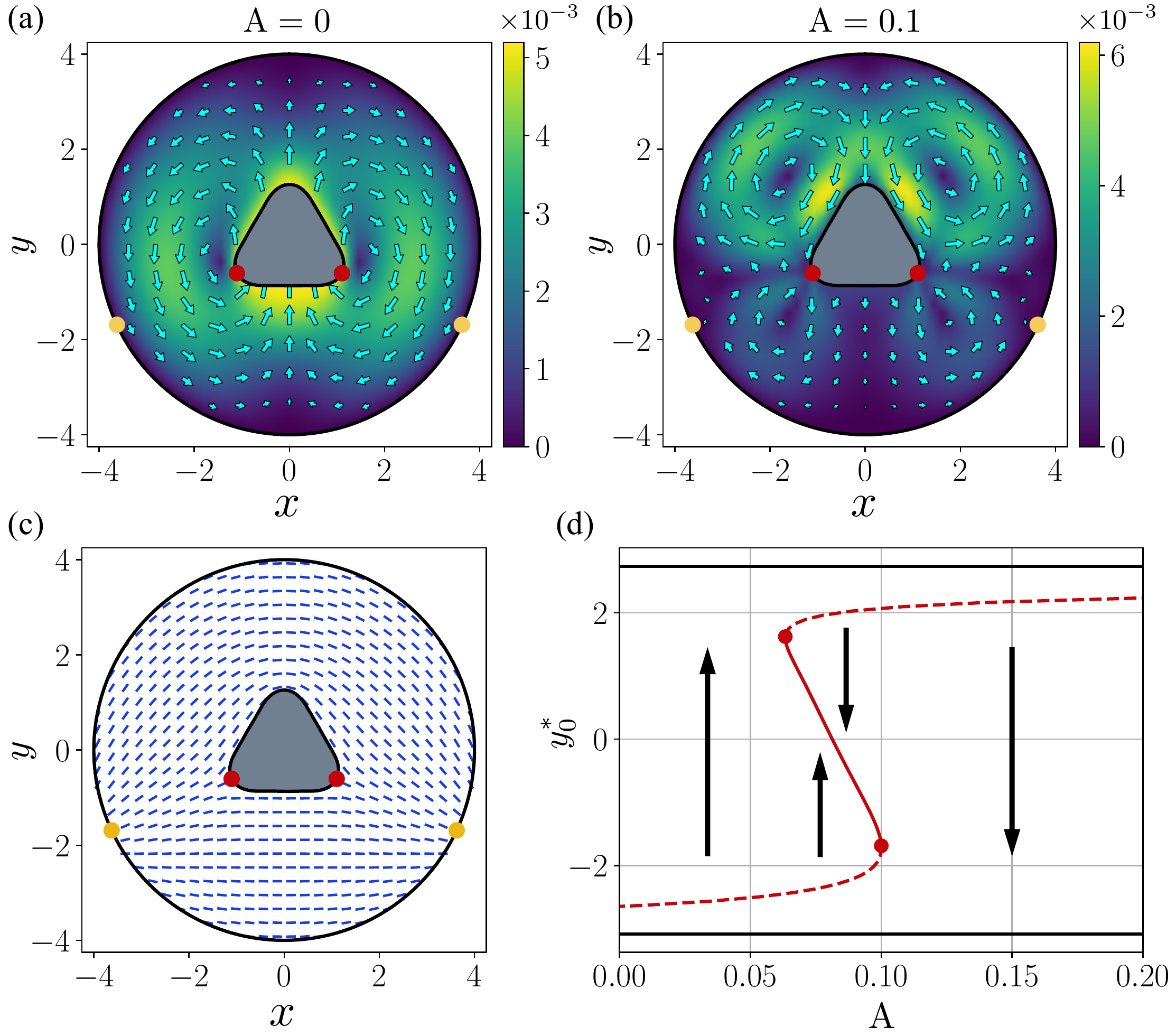}
    \caption{A rounded triangle with circular confinement. (a) The velocity field for the case of no active stress, $\A=0$, with anchoring strength $w=10$ on the confined body and $w = 1$ on the outer boundary. Reducing the LC bend above the body is more energetically favorable than the attraction of the inner and outer defects in this case, so the total elastic fluid stresses drive the body upward. See Movie M1. (b) Adding a contractile active stress, $\A=0.1$, results in a downward flow in the bent region above the body, counteracting the elastic forces, resulting in a downward body motion. See Movie M2. (c) The LC director field corresponding to both (a) and (b). Red/yellow dots again show the locations of the $-1$/$+1$ surface defects, which are connected by a nearly straight director line. (d) A bifurcation diagram showing the equilibrium vertical position $y_0^*$ of the confined triangle's centroid as 
    a function of $\A$, for the same anchoring strengths as in (a,b). Dashed and solid lines correspond to unstable and stable fixed 
    points. Saddle-node bifurcations occur at $(\A,y_0^*)\approx(0.06,1.6)$ and $(\A,y_0^*)\approx(0.1,-1.7)$. The body settles to a stable interior position for $\A\in(0.06,0.1)$.}
    \label{fig: one_confined_triangle}
\end{figure}

Our next example breaks up--down symmetry: we replace the inner cylinder in the previous example with a rounded triangular body. For $t \in [0,2\pi)$, the body is parameterized as $\bm{r}(t) = \beta(t)(\cos t, \sin t)$ where $\beta(t) = 1 - 0.03(6 \sin (3 t)+ \cos(6 t) - 1)$. Defect positions in the linear problem are placed near two tips of the triangle, and the nonlinear problem settles their ultimate locations.

Even in the case with no active stress, $\A=0$, the elastic stresses result in a force on the body and a fluid flow. Figure~\ref{fig: one_confined_triangle}(a) shows the instantaneous velocity field and surface defect positions when the triangular body is positioned at the origin, computed using $N_\Gamma=512$ surface gridpoints on each surface. Once again, tangential anchoring with strengths $w=10$ and $w=1$ on the inner and outer boundaries are imposed, respectively. The LC director field is shown in Figure~\ref{fig: one_confined_triangle}(c), as realized experimentally for triangular particles by Lapointe et al. \cite{lms09}.

The surface defects reside at the corners of the triangle where the curvature is largest
\cite{cs23}. The director lines connecting the inner and outer surface defects are roughly normal to both  boundaries, visible in Figure \ref{fig: one_confined_triangle}(c). However, these defect positions also result in a large bent LC region above the triangular body, which stores a large LC elastic energy. The area of this bent region, and its stored energy, is reduced when the triangle moves upward, which is why the body experiences an upward force. Evolving the system forward in time, with $\dot{\x}_0 = \U(\x_0)$ (and imposing left--right symmetry), the confined triangle moves vertically towards a fixed point, $\x_0^*=y_0^* \hat{\y}$. A movie of the dynamics is included as Movie M1. Time-stepping is performed with fourth-order accurate Runge--Kutta scheme, and the defect locations selected by the nonlinear solver are carried forth to seed the solver at the next timestep.

Figure \ref{fig: 
one_confined_triangle}(b) shows the velocity field for the case of a small contractile active stress, $\A = 0.1$ (see also Movie M2). The large bent region of the LC above the triangle drives a downward activity-driven flow there, which counteracts the upward force from LC elasticity, and additional vortex pairs appear above and below the body. Once again, a competition between the effects of elasticity and activity governs the fixed points and their stability.

Figure \ref{fig: one_confined_triangle}(d) shows the equilibrium positions of the triangle's centroid as the activity strength is varied in the left--right symmetric problem ($x_0=0$ is imposed throughout). For small activity, e.g. $\A=0$, the body generally moves upwards to reduce the total LC elastic energy. However, for a body placed sufficiently close to the boundary, $y_0\lesssim -2.65$, the surface defects on the inner and outer boundary become close to one another, and their attraction pulls the body in the opposite direction.

Adding a contractile active stress, as the activity parameter is increased, the activity-induced flow contributes a downward force. This flow eventually overcomes the elasticity-driven upward motion at $\A \approx 0.06$. At this point, a stable equilibrium point appears through a saddle-node bifurcation, which  
tends downwards with increasing activity. At $\A \approx 0.1$, a secondary saddle-node bifurcation annihilates the stable equilibrium point, and the strength of the 
contractile activity is sufficient to push the triangle to the bottom of the confining boundary, where eventually the outer surface defects ensnare the body permanently. Hysteresis is also observed: starting from a stable fixed point, by decreasing then increasing the activity, or vice versa, instead of returning to the same stable fixed point, the body can collapse irrecoverably from the boundary.

For $\A < 0$, the extensile activity instead drives an upward flow across the large bend above the apex of the triangle, and the body experiences an even larger upward force.

\subsection{Multibody interactions: two identical cylinders under confinement}
\label{subsec: Two cylinders}

\begin{figure}
    \centering
    \includegraphics[width=0.8\linewidth]{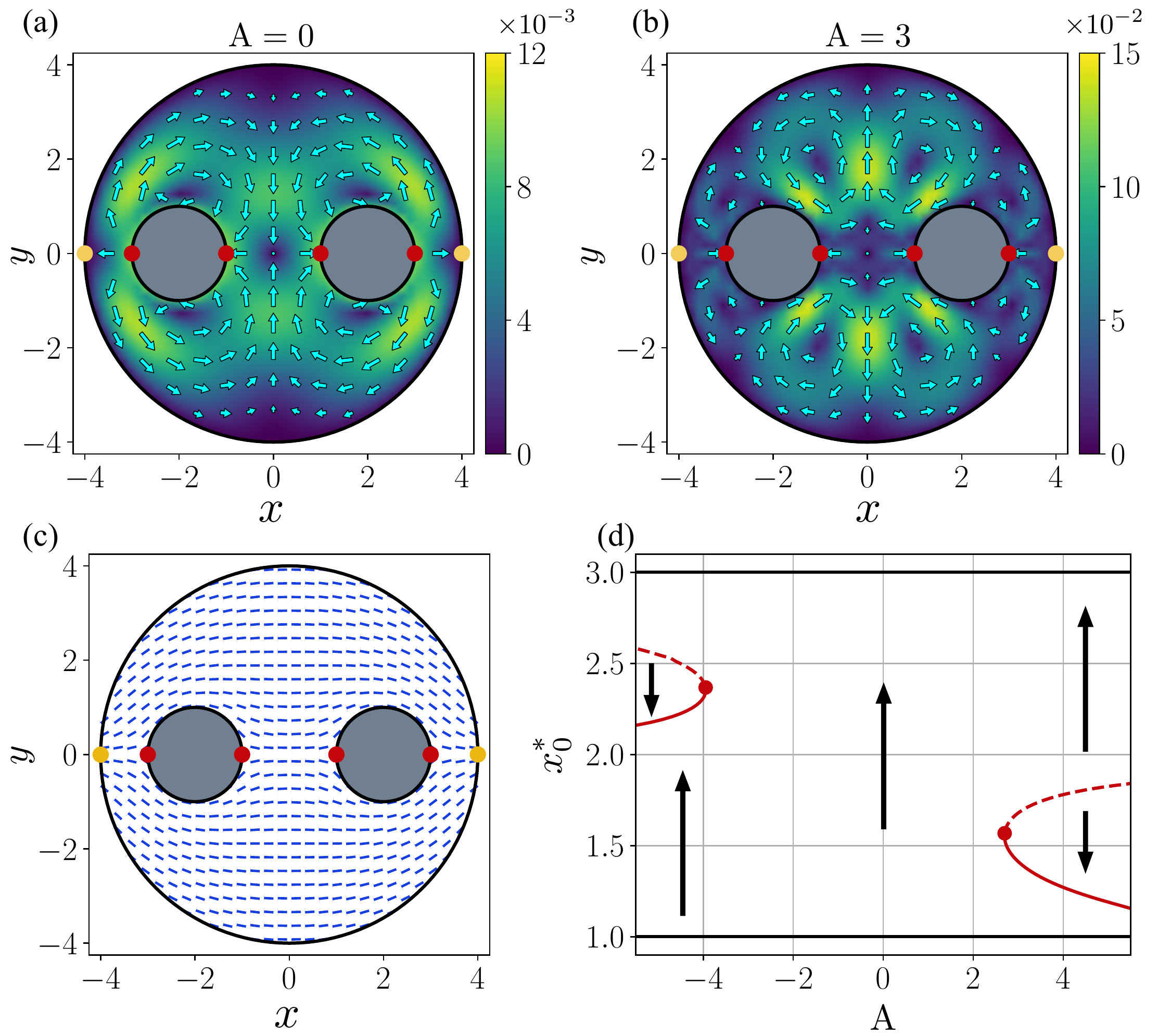}
    \caption{Two confined identical cylinders, with assumed up--down symmetry. (a) The velocity field with no activity, $\A = 0$, with anchoring strength $w=10$ and $w=1$ on the inner and outer boundaries, respectively.
    The two confined cylinders are placed at $(\pm 2, 0)$. 
    (b) As in (a), but with contractile active stress, $\A = 3$. (c) The LC director field corresponding to (a,b). (d) A bifurcation diagram showing the equilibrium horizontal displacement $x_0^*$ of the rightmost interior body as a function of the activity parameter, $\A$, for $w = 10$ and  $w=1$ on the inner and outer boundaries, respectively. Dashed and solid lines correspond to unstable and stable fixed points. Saddle-node bifurcations occur at $(\A,x_0^*)\approx (-3.9,2.35)$ and $(\A,x_0^*)\approx (2.7,1.55)$.}
    \label{fig: two_confined_cylinders}
\end{figure}

Next, we turn to multibody interactions, starting with the case of two identical cylinders in a confined domain. For large anchoring strengths, analytical expressions for the force on each body were derived in Ref.~\cite{cs24}. There, it was shown that for distances $2x_0 \gtrsim 4.33$, between the body centers, the energy-minimizing defect locations all fell along the $x$-axis, and the director field was up--down symmetric. The bodies in this configuration were repelled from one another. However, below this critical distance, the defect positions slid continuously along the surface, increasing the distance between the innermost defects, and the interaction between the particles shifted from repulsion to attraction.

Here, we only consider the up--down symmetric equilibria: the initial seed from the linear problem assumes defect locations collinear with the line of centers between the bodies, and the solution to the nonlinear problem shown, at which the energy is stationary, selects the same solution. Even if this is a saddle point for the energy in the current model, this configuration may still speak to important biological problems in which the defect is essentially pinned, for instance at the centrosomes of a mitotic spindle \cite{lmbm17,mkbmsn26}, or at fabricated obstacles \cite{fgsa22}.

We again set $w=10$ and $w=1$ on the inner and outer boundaries, respectively, and use $N_\Gamma=512$ surface gridpoints on each surface. Figure~\ref{fig: two_confined_cylinders}(a,c) show the velocity field and LC configuration with no activity, $\A=0$. The two $-1$ defects facing each other between the bodies result in a large elastic repulsion. Contributing to this repulsion is the attraction of each body to the $+1$ surface defects on the container wall. The associated flow field includes a stagnation point at the origin, as expected given the symmetry of the problem, and vortex dipoles are observed attached to each cylinder. 

Upon introducing activity, the interactions between all boundaries are affected. Upon introducing a contractile active stress, shown in Figure~\ref{fig: two_confined_cylinders}(b), the large vortex dipoles appear detached from the cylinder surfaces, and the flow now carries material vertically away from the origin, rather than towards it. The bodies continue to repel each other. The inclusion of an extensile active stress does not qualitatively affect the flow field, though the attached vortices appear to be detached from the body surface (an example with $\A=-2$ is included as Movie M3). 

For large contractile activity, surfaces all begin to pull on each other in the collinear direction, and if the two interior bodies start sufficiently close, they can become bound by this effective suction force. For large extensile stress, the total repulsion results in the appearance of a stable fixed point for each body. The situation is presented as a bifurcation diagram in Fig.~\ref{fig: two_confined_cylinders}(d), showing the fixed points of the rightmost inner body, $\x_0^*=x_0^*\hat{\x}$ and their stability. For $\A$ within the range $-3.9 \lesssim \A \lesssim 2.7$, elasticity dominates and the cylinders relax to the outer walls. Two saddle-node bifurcations arise once the activity strength is increased enough to compete with the elastic force. 

\subsection{Two confined triangles: extensile bend-driven active flow plays a stabilizing role}
\label{subsec: Two confined triangular cylinder}

For the next example, we study two interacting triangular bodies. Lapointe et al.\ showed experimentally that the elasticity-mediated interactions between two triangular bodies in a nematic LC can either be attractive or repulsive, depending on their positioning relative to the director angle far away, and upon their relative orientations \cite{lms09}. Analytical solutions in the one-constant approximation were then derived by Chandler \& Spagnolie \cite{cs24}. But the roles of active fluid stresses, and of particle confinement, have not been investigated.

\begin{figure}
    \centering
    \includegraphics[width=0.8\linewidth]{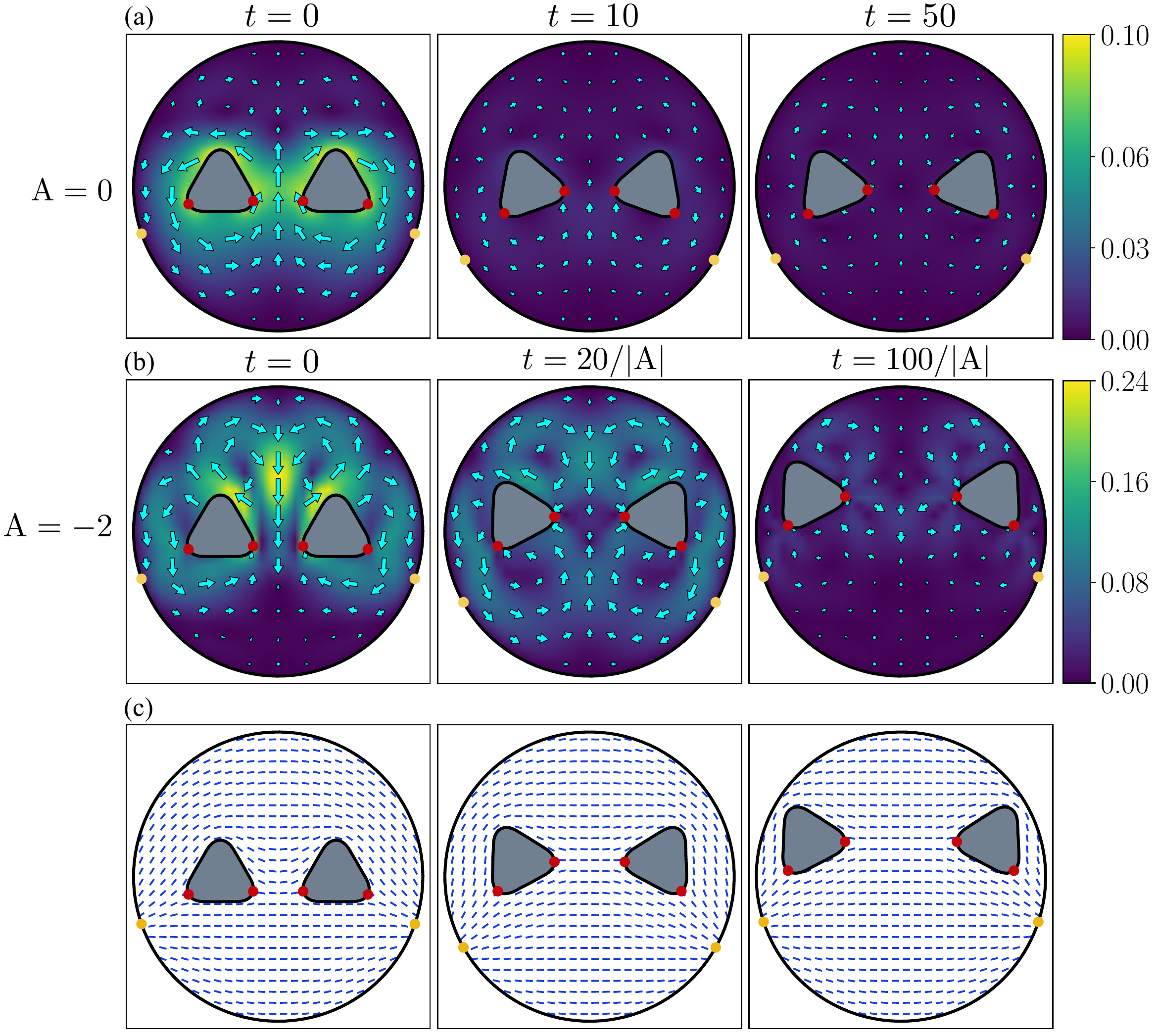}
    \caption{Two confined triangles. (a) The velocity field for zero activity, $\A = 0$,
    at times $t= 0, 10, 50$ with anchoring strengths $w = 10$ and $w=1$ on the inner and outer boundaries, respectively. See Movie M4.
    (b) The same initial state as in (a), but with an extensile active stress, $\A = -2$. The dimensionless time is here scaled by $|\A|$. See Movie M5. (c) The LC director field configuration corresponding to (b). These simulations all appeared stable to small perturbations of the initial body positions and orientations.}
    \label{fig: two_confined_triangular_cylinders_1}
\end{figure}

Figure~\ref{fig: two_confined_triangular_cylinders_1}(a) shows the dynamics with no activity at three different moments in time (see also Movie M4). Additional short-range repulsion forces between bodies, and between each body and the container wall, are included in these simulations, of the form $d^{-1}\exp(-d/0.05)\hat{\bm{d}}$, where $d$ is the minimum distance between the two boundaries and $\hat{\bm{d}}$ is the unit vector between the two closest points. The initial orientation of the two bodies results in a shared repulsion (as in \cite{lms09,cs24}), as well as a torque and counter-torque, and the bodies drift apart and rotate in response. Their rotation draws two $-1$ inner surface defects towards each other, increasing the respective lateral forces, and driving an even stronger repulsion. The bodies eventually settle, their outer $-1$ defects in close proximity to the two $+1$ defects on the container walls. 

Figure~\ref{fig: two_confined_triangular_cylinders_1}(b,c) shows a similar time series, including the corresponding LC configuration at each time, but with the inclusion of an extensile active stress, $\A=-2$ (see Movie M5). No major qualitative differences were observed. The active stress initially invites a downward flow along the $y$-axis, which helps to stabilize the dynamics (to be discussed in more detail below). The bodies are driven further upward in the domain before they settle, when compared to the $\A=0$ setting. By $t = 100/|\A|$ the bodies have relaxed to a configuration largely similar to that of the passive case.

\begin{figure}
    \centering
    \includegraphics[width=1.0\linewidth]{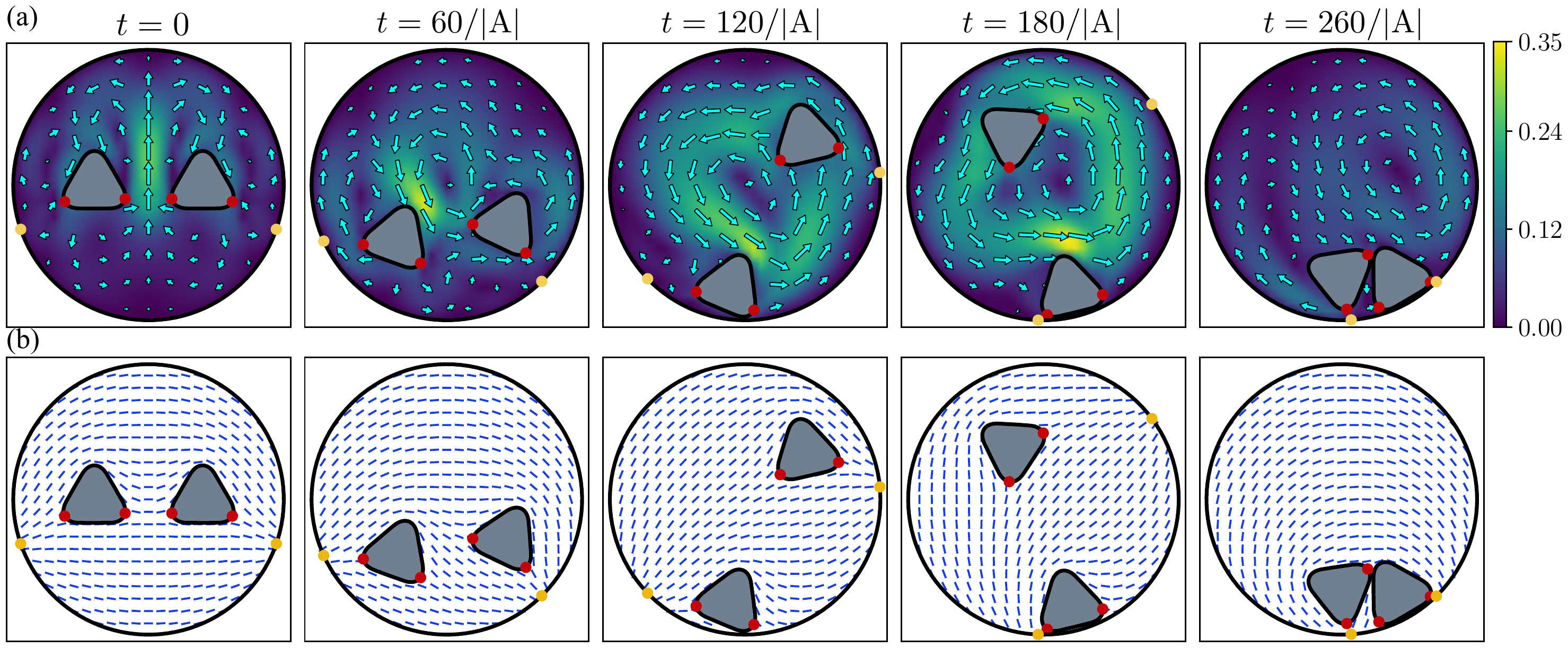}
    \caption{The velocity field (a) and LC configuration (b) for two confined triangles with a contractile active stress, $\A=2$. A symmetry-breaking instability emerges at small times (see Fig.~\ref{fig: Instability_Mechanism}), and bodies explore much of the fluid domain before ultimately settling in contact with one another.}
    \label{fig: two_confined_triangular_cylinders_2}
\end{figure}

\begin{figure}
    \centering
    \includegraphics[width=0.7\linewidth]{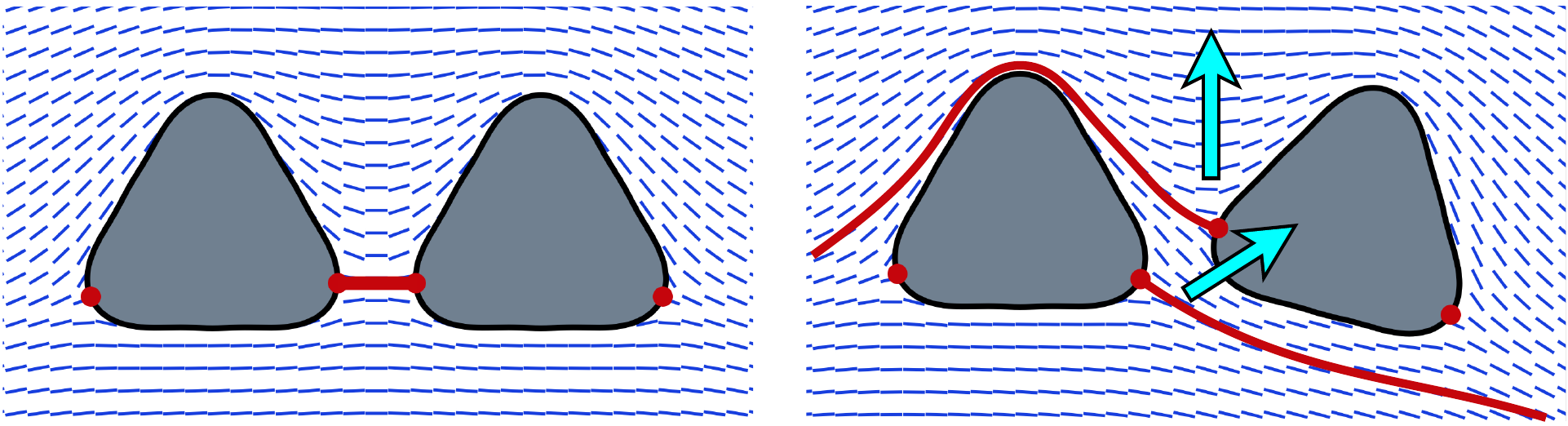}
    \caption{The mechanism of instability in Fig.~\ref{fig: two_confined_triangular_cylinders_2}. (Left) The innermost $-1$ surface defects on two side-by-side triangular bodies are connected by a short director line (highlighted in red). (Right) Rotating the second body (the rightmost body) clockwise breaks this director line, resulting in a large asymmetric LC bend between them, and shifting the large bent region above them towards the right. A contractile active stress, shown as cyan arrows, then confers the second body with an additional clockwise torque, resulting in continued rotation. An extensile stress would instead be restoring, consistent with the stable dynamics seen in Fig.~\ref{fig: two_confined_triangular_cylinders_1}(b).}
    \label{fig: Instability_Mechanism}
\end{figure}

In both cases above, no substantial changes were observed in the dynamics upon perturbing the initial body positions. This was not the case with the addition of a contractile active stress, however. Figure~\ref{fig: two_confined_triangular_cylinders_2} shows the same problem but with $\A=2$ (see Movie M6). Unlike in the previous cases, by slightly rotating the second body (on the right), a symmetry-breaking instability is observed. At $t=0$, a director line connects the two innermost defects over a short distance. But, concordantly with the body rotation, this director line is broken, as shown in Figure~\ref{fig: Instability_Mechanism}. At the same time, the large bent region between the triangular bodies shifts rightward. The contractile active stress in that region, and similarly that in a bent region just below the second body's inner defect, generates a larger torque on the second body, encouraging continued rotation. If the active stress is extensile, these contributions are instead restoring. Thus, the mechanism which drives the classical active bend instability here can play a stabilizing role. 

At longer times, the bodies undergo a complex dance that sweeps them across much of the fluid domain. By $t =  60/|\A|$ both bodies have rotated clockwise and drifted downward. Subsequently, the second body is thrust upward along the outer container wall, advecting in a domain-sized, activity-driven current. At each moment, the defects on the outer container wall tend to track the defects on the nearest body. At $t=180/|\A|$, the bodies enter a configuration that has been associated with pure elastic attraction \cite{lms09,cs24}: the large bending of the LC around the upper triangle begins to impart a significant, downwards elastic force on the body. The lower body remains pinned to an outer wall defect, so the upper body begins its descent alone in response. Finally, the upper body collides with the lower body, and settles tightly against the container wall, as the two bodies come to rest.

\subsection{Chiral bodies: activity- and anchoring-driven rotation of a confined gear}
\label{subsec: confined gear}

\begin{figure}
    \centering
    \includegraphics[width=0.8\linewidth]{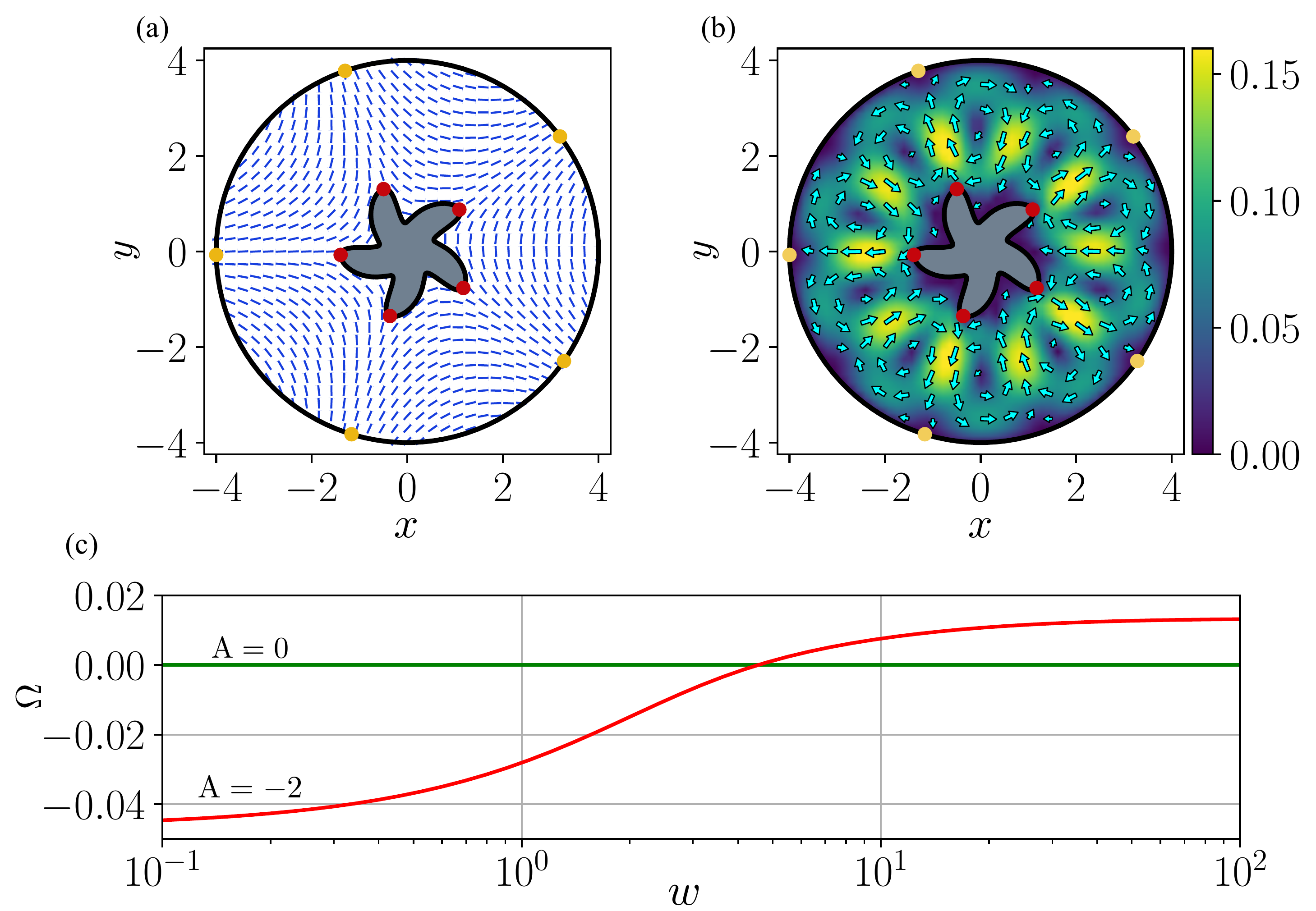}
    \caption{A chiral body in an active nematic. (a) The LC configuration with anchoring strengths $w = 10$ and $w=0.01$ on the gear
    and outer boundaries, respectively.
    (b) The activity-driven velocity field for $ \A = -2$, which includes a counter-clockwise gear rotation, $\Omega>0$ (see Movie M7). (c) The rotation rate for a range of anchoring strengths. The rotation rate is linear in the activity parameter, $\A$, so the rotation rates shown change sign for the same strength of contractile stress.}
    \label{fig: confined gear}
\end{figure}

Finally, we study the dynamics of a chiral, gear-shaped body in an active nematic, a problem which has seen recent experimental \cite{rzd23} and analytical \cite{ha23} attention. The gear boundary is parameterized by twisting a shape with $M$-fold symmetry in the complex plane, $x(t)+iy(t) = a R(t) \exp(i [t-c R(t)])$, where $R(t) = 1+d\cos(Mt)$ and we take $(a,M,d,c) = (1,5,0.4,0.4)$. As an example, we choose to assign a topological charge of $-3/2$ to the gear, and place it in a circular confinement. The defect placements are seeded in the linear problem at the tips of the gear's teeth.

Figure~\ref{fig: confined gear}(a) shows the equilibrium director field, for inner and outer anchoring strengths $w=10$ and $w=0.01$, using $N_\Gamma=512$ gridpoints on both surfaces. With no activity, due to the circular shape of the outer boundary, the gear and LC configuration shown could be rotated by any angle without affecting the energy, so there is no elastic torque on the body, and thus the rotation rate of the gear, $\Omega$, is zero. Similarly, by symmetry there is no elastic force on the gear.

We now introduce to this director field an active extensile stress, with $\A = -2$, resulting in the velocity field shown in Fig.~\ref{fig: confined gear}(b), which includes a counter-clockwise gear rotation rate $(\Omega>0)$ (see Movie M7). Fluid is transported outward away from the gear's teeth, and inward towards the gear's roots, resulting in a beautiful pattern of ten counter-rotating vortices. 

The gear experiences a different active stress, and presents a different surface area to the fluid, on either side of each tooth. For a fixed activity parameter, changing the anchoring strength, which reorients the active stress near the gear surface, can result in a direction reversal of the gear's rotation (while changing the sign of $\A$ simply changes the sign of $\Omega$). In the limit of large anchoring strength, the active suction force provided by the tangential director field along the longer tooth edge results in a positive rotation rate (counter-clockwise rotation). In the limit of zero anchoring strength, the chiral body samples the flow field due to a pure $-3/2$ topological defect, and the ensuing rotation rate is negative (clockwise rotation). The rotation rates for a range of different anchoring strengths are shown in Fig.~\ref{fig: confined gear}(c). For anchoring strengths $w>10$, we use $N_\Gamma=1000$ gridpoints along the gear to successfully resolve the boundary layer of size $O(1/w)$ near each defect. For $\A = -2$, as the anchoring strength on the gear is increased from $ w = 0.1$, the rotational velocity increases from $\Omega \approx - 0.044$ to $\Omega \approx 0.015$, changing sign at $w \approx 5$. 

\section{Conclusion}
\label{sec: Conclusion}
In this paper, we developed a boundary integral method for computing the director fields, velocity fields, and immersed body dynamics in either an elastostatic nematic liquid crystal or active nematic in two dimensions. The method is second-order accurate in the surface grid diameter, and (for problems with an active stress) third-order accurate in the bulk mesh diameter. Challenges overcome in the work include a method for introducing non-trivial topological charges on each body, and resolving boundary layers near surface defects/pseudodefects both on and off the boundary. 

The method was used to study a range of example problems, each revealing fundamental physical features. Body geometry largely determines the surface defect positions, and these in combination determine where globally the LC distortion is strongest. In the active setting, large bent LC regions generate director-orthogonal flows, which provide intuition for understanding and predicting body stability and expected dynamics. We hope these basic principles will motivate new experiments in the near future. 

There are a number of possible improvements to the numerical method provided here. First, higher-order methods for evaluating volume potentials on complex two-dimensional domains have been developed elsewhere \cite{anderson2023fast,anderson2024fast,akk20}, and could be implemented in this setting. Second, the convergence properties of the nonlinear solver currently depend on the initial estimate of the pseudodefect locations. Analytical solutions in the limit of large anchoring strength might be leveraged to improve speed and accuracy \cite{cs23,cs24}. We also used in the dynamics that defect locations at each moment in time seed the subsequent timestep with their approximate placement. Although the nonlinear solver ultimately selects their locations which result in a stationary energy, it is possible that energy minimizing solutions can become energy saddle points at critical moments in time by this approach. Defect pinning may nevertheless still lead to the selection of these saddle point locations, as noted in \S\ref{subsec: Two cylinders}. We have also in this work chosen a priori the topological charges on each body. Future efforts might perform a broader optimization, which varies the numbers and types of defects on each body. An extension of the work to three dimensions is also appealing, but considerable challenges are expected there unless the director field only weakly deviates from uniformity (for then the deviation is harmonic to leading order). Advancing the FMM quad-tree structure from timestep to timestep would also provide a substantial speedup. 

Topological defects should also be possible to place in the fluid using this method, as immersed bodies of vanishing size. This would allow for fast computation of the elastic attraction and repulsion of defects of opposite and like charge \cite{tdy02,vg16,ts17,hs20}, geometry-induced formation and transport of pair-defects \cite{spp26}, and the ways in which activity modifies these interactions \cite{gbmm13,Giomi2014,srmb18,cel18,ts19,acmb21,miyazako2025defect}. Although the examples given all used tangential anchoring, the method also covers other cases, including homeotropic (normal) surface anchoring.

The stability of the confined cylindrical body in the concentric configuration is due a more complete study at more general rotational viscosity. The inclusion of additional timescales is expected to at least mollify, but possibly change qualitatively, the strong dependence on the perturbation direction noted in \S\ref{subsec: Offset confined cylinder}. And one unexpected finding during the development of the method may have broader consequences for numerous biological systems: the insertion of a generic body into an elastostatic active nematic in two dimensions results in a fluid flow which is unbounded at infinity. More practically, this result shows that the shapes of confining boundaries will play an outsized role in governing immersed body dynamics. The surprisingly restorative nature of the extensile bend-driven active flow, in the setting of the two triangular bodies, will hopefully motivate new work as well.

\section*{Supplementary videos}
The supplementary movies may be viewed at \url{https://people.math.wisc.edu/~spagnolie/publications.html}.

\begin{itemize}
  \item \textbf{Movie M1.} A rounded triangular body in circular confinement with no active stress, $\A=0$, and anchoring strengths $w=10$ on the body and $w=1$ on the outer boundary. 

  \item \textbf{Movie M2.} As in Movie M1, but with a contractile active stress, $\A=0.1$. The activity-driven flow above the body counteracts the elastic force, and the body moves downward.

  \item \textbf{Movie M3.} Two identical confined cylinders with an extensile active stress, $\A=-2$, and anchoring strengths $w=10$ on the cylinders and $w=1$ on the outer boundary, with up--down symmetry assumed.

  \item \textbf{Movie M4.} Two confined triangular bodies with no active stress, $\A=0$, and anchoring strengths $w=10$ on the bodies and $w=1$ on the outer boundary. The bodies repel, rotate, and settle near the defects on the container wall.

  \item \textbf{Movie M5.} As in Movie M4, but with an extensile active stress, $\A=-2$. The dynamics remain stable and the bodies relax to a configuration similar to the passive case.

  \item \textbf{Movie M6.} As in Movie M4, but with a contractile active stress, $\A=2$, and a small initial rotation of the second body. A symmetry-breaking instability emerges, and the bodies explore much of the fluid domain before coming to rest in contact.

  \item \textbf{Movie M7.} A chiral, gear-shaped body of topological charge $-3/2$ in circular confinement with an extensile active stress, $\A=-2$, and anchoring strengths $w=10$ on the gear and $w=0.01$ on the outer boundary. The gear rotates counter-clockwise.
\end{itemize}

\section*{AI disclosure statement} Anthropic's Claude Fable 5.2 was used to improve the code efficiency, vectorizing some functions, to identify additional references, to check some derivations and error estimates, and as a mock reviewer, which identified some improvements to notation and organization. The authors take full responsibility for the content of the published article.

\section*{Authorship contribution statement}

\textbf{Carsen Grote:} Methodology, Software, Validation, Formal analysis,
Investigation, Visualization, Writing - original draft.
\textbf{Thomas G.\ J.\ Chandler:} Formal analysis, Supervision, Writing - review \& editing.
\textbf{Saverio E.\ Spagnolie:} Conceptualization, Methodology, Software, Formal analysis,
Supervision, Writing - review \& editing.

\section*{Acknowledgments} 
SES acknowledges support by the NSF, grant DMS-2527011. TGJC acknowledges support from start-up funds provided by the UNC--Chapel Hill.

\appendix
\section{Topological charge balance} \label{sec: Appendix Confining boundary}
The number of pseudodefects along the 
confining boundary is uniquely set given the number of surface pseudodefects on each internal boundary. The assumption of zero bulk defects provides that derivatives of $\theta$ are continuous and smooth in the bulk, and so Green's theorem may be applied to the identity $\int_{\Omega}  (\theta_{yx} - \theta_{xy} ) \,\mathrm{dA} = 0$, revealing the relation
\begin{gather}
   \sum_{k=1}^N\int_{\Gamma_k} \partial_s \theta(\x) \,\mathrm{ds}_{\x} = \int_{\Gamma_0}
   \partial_s \theta (\x) \,\mathrm{ds}_{\x},
\end{gather}
where all bodies are traversed counter-clockwise.
Thus the total change in $\theta$ along the union of the confined bodies 
must equal that along the confining boundary. We can rewrite the left-hand side of the above
equation in terms of the charge on each body, 
\begin{gather}
    2\pi\sum_{k=1}^N m_k = \int_{\Gamma_0}
    \partial_s \theta (\x) \,\mathrm{ds}_{\x}.
\end{gather}
Therefore the charge of the outer boundary is $\sum_{k} m_k$. Recalling the relationship between number of surface pseudodefects and resulting 
topological charge of a boundary in $(\ref{eqn: Topological Charge})$,
the number of pseudodefects on the confining boundary is uniquely set to $D_0 = 2(1 -
\sum_{k} m_k)$ once the number of pseudodefects on each confined body are selected.
Note that $+1$ pseudodefects are placed along the surface of the confining boundary, 
though they provide the confining boundary with charge in the same manner 
as the $-1$ pseudodefects placed along the confined boundaries. This is due to the 
fact that when integrating along the confining boundary, the $-1$ surface 
pseudodefects are effectively traversed in the clockwise direction.

\section{Incompleteness of the standard Green's representation}\label{sec: Appendix Imcompleteness}
Define the topological charge $m_k$ of body $k$ with boundary $\Gamma_k$ as $m_k = \frac{1}{2\pi}\oint_{C} \partial_s \theta(\x) \, \mathrm{ds}_{\x}$
where $C$ is any closed curve encompassing $\Gamma_k$ and not intersecting 
any other bodies. For any densities $\sigma$ and $\mu$ defined on $\Gamma$
the  BIE representation in \eqref{eq: bulk BIE}, $\theta = \SL[\sigma] - \DL[\mu]$,
produces zero charge on $\Gamma_k$.
This is shown by inserting this representation into the definition of $m_k$, 
\begin{gather}
    2\pi m_k = \oint_{C}\partial_s \left[ \int_{\Gamma}G(\x - \y) \sigma(\y) - \frac{\partial G}{\partial \nu_{\y}} (\x - \y) \mu(\y) \, \mathrm{ds}_{\y}\right] \mathrm{ds}_{\x}.
\end{gather}
As $C$ does not intersect the boundary, the integrands $G(\x - \y)$ and $\partial G/\partial \nu_{\y}(\x - \y)$ are smooth and the order 
of integration may be changed to find that 
\begin{gather}
    \begin{split}
    2\pi m_k &= \int_{\Gamma}\sigma(\y)\left[\oint_{C}\partial_sG(\x - \y)\,\mathrm{ds}_{\x}\right]
    - \mu(\y)\left[\oint_{C}\partial_s \frac{\partial G}{\partial \nu_{\y}} (\x - \y)\, \mathrm{ds}_{\x}\right] \, \mathrm{ds}_{\y}\\
    &= 0.
    \end{split}
\end{gather}
The resulting integrals of arclength derivatives of $G$ and $\partial G/\partial \nu_{\y}$ are zero along the closed curve. Therefore a body with a nonzero topological charge cannot be represented. The decomposition presented in \eqref{eq: theta decomposition} 
remediates this by adding the charge through the argument function $\eta(\x)$ to the single-valued solution
$\Theta$, 
\begin{gather}
      \frac{1}{2\pi}\oint_C \partial_s\Big(\Theta +  \sum_{j=1}^Nm_j\eta_j\Big)\,\mathrm{ds} = 0 + m_k
\end{gather}
where $m_k$ remains due to the assumption that $C$ encloses only body $k$.

\section{Convergence tests}\label{sec: convergence tests}

\begin{figure}
    \centering
    \includegraphics[width=0.8\linewidth]{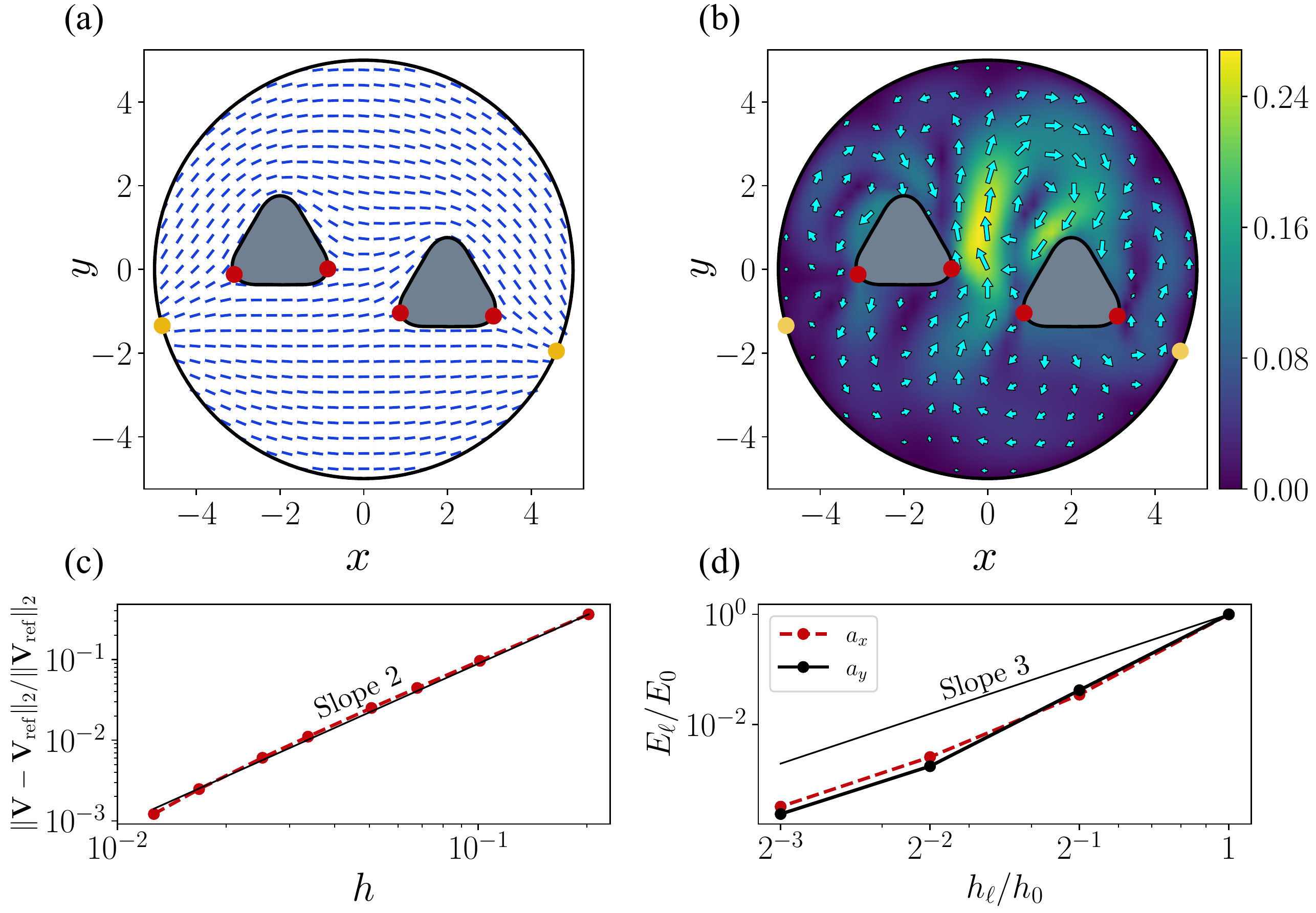}
    \caption{Rigid body motion convergence. (a) The director field for
    two offset triangles with $w = 10$ on the confined triangles and 
    $w = 1$ on the outer boundary.
    (b) The velocity field corresponding to (a), including an extensile stress $\A = -2$. (c) Convergence test for the translational and rotational velocities as the grid diameter $h=\max_i h_i$ is refined. $\V_{\text{ref}}=(\U,\Omega)_{\text{ref}}$ is a computed solution on a fine grid with $N_\Gamma = 2048$ points on each boundary. The black line corresponds to second-order convergence. (d) Convergence test of the two $x$ and $y$ components of the  active flow vector $\a(\x)=(a_x,a_y)$ at the rightmost pseudodefect location $\x$ on the rightmost triangle ($E_\ell/E_0$ is defined in the text). The black line corresponds to third-order accuracy in the area mesh diameter at the $\ell$-th level, $h_\ell$. 
    }\label{fig: convergence}
\end{figure}

To validate the code, we study the setup shown in Fig.~\ref{fig: convergence}(a), two offset rounded triangles in confinement. The anchoring strength is $w=10$ on the two immersed bodies, and $w=1$ on the outer container wall. An extensile active stress is included, with $\A=-2$. The resulting flow is shown in Fig.~\ref{fig: convergence}(b). Figure \ref{fig: convergence}(c) shows a comparison of the translational and rotational velocities, $\V:=(\U,\Omega)$, of the rightmost body, and those of a reference solution, computed using a fine grid with $N_\Gamma=2048$ points. Second-order accuracy in the grid diameter, the maximum gridspacing along the surface, is confirmed. 

Figure~\ref{fig: convergence}(d) considers the two components of the active flow integral $\a(\x)$, from \eqref{eq: a}, again compared to reference values using the fine grid above, where $\x$ is the position of the rightmost defect on the rightmost triangular body. Each level of mesh refinement is constructed by taking the previous mesh and splitting each triangle into four triangles. $h_\ell$ is the average triangle diameter on the $\ell$th level mesh, and $E_\ell$ is the error of the $\ell$th level of refinement as compared to the finest surface grid. Both axes are made relative by dividing by the coarsest grid spacing $h_0$ and the error at the coarsest grid $E_0$, respectively. The mesh is adequately refined near boundaries and surface defects, and the expected third-order accuracy appears to be achieved.

\bibliographystyle{unsrt}
\bibliography{Bib}

\end{document}